\documentclass[twocolumn,prd,nofootinbib,superscriptaddress]{revtex4-2}
\usepackage{color}
\usepackage{amsmath}
\usepackage{amssymb}
\usepackage{mathrsfs}
\usepackage{graphicx}
\usepackage{booktabs}
\usepackage{bm}
\usepackage{placeins}
\usepackage{url}
\usepackage{xspace}

\newcommand\mnras{MNRAS}

\newcommand\apjl{ApJL}
\newcommand\apjs{ApJS}

\newcommand\SkipNeuralNets[1]{}
\newcommand\skipme[1]{}

\newcommand\lnLmarg{ \ln{\cal L}_{\rm marg}{}}

\newcommand\optional[1]{}
\newcommand\unit[1]{{\rm #1}}

\newcommand{\adxGridRows}{19{,}992}

\newcommand{\adxCosmoMc}{6.1\times10^{-3}}
\newcommand{\adxCosmoQ}{5.8\times10^{-3}}
\newcommand{\adxCosmodL}{1.2\times10^{-2}}

\newcommand{\postBulkPopulationNine}{267}

\newcommand{\SampleStressMassOne}{19.66}
\newcommand{\SampleStressMassTwo}{10.00}
\newcommand{\SampleStressSpinOne}{0.684}

\newcommand{\SampleStressNatalSpin}{0.034}

\newcommand{\SampleStressNatalMassMean}{10}
\newcommand{\SampleStressNatalMassWidth}{1}
\newcommand{\SampleStressNatalSpinMean}{0}
\newcommand{\SampleStressNatalSpinWidth}{0.05}

\newcommand{\fullSpinExampleDim}{9}
\newcommand{\fullSpinExamplePerComponent}{55}

\newcommand{\gmmFieldMean}{0.075}
\newcommand{\gmmFieldWidth}{0.05}

\newcommand\response[1]{{#1}}
\newcommand\mc{{{\cal M}_c}}

\def\RIT{Center for Computational Relativity and Gravitation, Rochester Institute of Technology, Rochester, New York
  14623, USA}

\newcommand{\llmfig}{ Generated with LLM assistance per Appendix~\ref{app:llm}.}
\begin{document}

\title{Likelihood reconstruction with RIFT}
\author{R. O'Shaughnessy}
\affiliation{\RIT}
\author{Y. Hemrattaphan}
\affiliation{Rochester Institute of Technology, Rochester, New York 14623, USA}
\author{J. Lange}
\affiliation{Cardiff University}
\author{A. Jan}
\affiliation{California Institute of Technology}
\author{M. Qazalbash}
\affiliation{\RIT}
\author{M. Zeeshan}
\affiliation{\RIT}
\begin{abstract}
Continuous event likelihoods enable population inferences using models in tension with individual events'
previously reported interpretations.
We describe a robust, verifiable, extensible framework to extract continuous likelihood estimates versus intrinsic
parameters and distance from the Rapid Iterative FiTting framework.
Our framework can efficiently provide marginalized likelihoods which preserve the full intrinsic dimension, as well as
dimensionally reduced alternatives which either suppress (marginalize over) or omit physical intrinsic degrees of freedom.
Using concrete population inference applications, we demonstrate that our approach enables reconstruction of the full joint
mass-spin-redshift distribution.  Using targeting enabled by population reweighting, we demonstrate how to identify
under-resolved parts of single-event likelihoods and remedy them using further evaluation; we conversely demonstrate
that not mitigating these defects can distort the recovered population model.
\end{abstract}
\maketitle

\section{Introduction}
\label{sec:intro}

Ground-based gravitational-wave (GW) detectors---Advanced LIGO
\cite{2015CQGra..32g4001L}, Virgo
\cite{gw-detectors-Virgo-original-preferred,2015CQGra..32b4001A}, and KAGRA
\cite{2021PTEP.2021eA101A}---continue to identify and characterize coalescing compact binaries
\cite{LIGO-O3-O3bcatalog,LIGO-O3-O3a_final-catalog,LIGO-O4a-cbc-catalog_results,LIGO-O4b-CBC-catalog},
using Bayesian inference to reconstruct the properties of each source in the census by comparing their observations with
the predictions of waveform models \cite{gw-astro-PE-lalinference-v1,gwastro-pe-bilby-2018,gwastro-PENR-RIFT,RevModPhys.94.025001}.
Viewed collectively, these catalogs form a critical census of merging compact binaries throughout the universe
\cite{LIGO-O2-Rates,LIGO-O3-O3a-RP,LIGO-O4a-cbc-population},
whose population properties increasingly provide precise clues as to the astrophysical origins of these binaries \cite{LIGO-O3-O3bpop,2022LRR....25....1M,gwastro-PE-Salvo-EvidenceForAlignment-2015,AstroPaper,Zevin_2017,MANDEL20221,2009LRR....12....2S,Thorne1977,gwastro-EventPopsynPaper-2016,2022ApJ...940..171R,2020ApJ...903L...5R,2021ApJ...921L..43Z}.
More generally, GW observations constrain the structure and evolution of the Universe
\cite{PhysRevLett.129.061102,2013arXiv1307.2638N,Holz_2005,PhysRevLett.108.091101,LIGO-GW170817-H0,Christensen_2019,Gair_2023};
test general relativity in the strong-gravity regime
\cite{PhysRevD.85.024041,2014LRR....17....4W,TestingGRPaper,LIGO-GW170817-TGR,LIGO-O3-O3b-TGR,2023PhRvD.108b4043M,2023PhRvD.107d4020M,LIGO-O2-TGR,2019PhRvL.123l1101I};
and probe the equation of state of matter at supranuclear densities
\cite{LIGO-GW170817-EOS,Baym_2018,gwastro-nucmatter-CapanoTewsEtAl2019,2020Sci...370.1450D,PhysRevD.101.123007}.

Hierarchical Bayesian inference provides a framework to collectively interpret the GW census,
combining reference single-event measurements in a joint analysis that accounts for source selection and measurement
error
\cite{ThraneTalbot2019,LIGO-P1600187-Farr-SelectionBiasaAndMonteCarlo,Vitale2020}.
Treating detections as independent realizations of an inhomogeneous Poisson process, its
likelihood contains integrals over each event's uncertain source parameters
\cite{2004AIPC..735..195L,gwastro-PopulationReconstruct-Parametric-Wysocki2018,ThraneTalbot2019,LIGO-P1600187-Farr-SelectionBiasaAndMonteCarlo,Vitale2020},
usually performed via reweighting posterior samples from a reference parameter-estimation analysis.
Their accuracy therefore depends on whether this numerical operation (a Monte Carlo integral) faithfully captures the
ideal calculation (an integral of a likelihood times a prior).

Finite-sample errors can limit the population features accessible to a growing catalog
\cite{2022arxiv220400461e,2023MNRAS.526.3495T}.
Narrow populations, or other population features in strong tension with any event's reference analysis,  pose a
potentially insurmountable difficulty:  an event may have too few event samples to resolve the required integrals.
While in principle more samples can be produced, doing so may come at ruinous expense upstream (to repeat and extend the
source parameter inference) and for the population
inference calculation itself (to carry around at times orders of magnitude more per-event evaluations necessary to carry
out the calculation).
Continuous approximations provide an alternative, with accuracy that depends on both the available data and the fidelity of the approximation.

Following previous work, two complementary approaches construct continuous event likelihoods for population inference.
One fits reported posterior samples with kernel density estimates (KDEs) or Gaussian mixture models (GMMs),
then removes the analysis prior to recover the corresponding likelihood shape
\cite{2015PhRvD..91d3002L,gwastro-pop-GolombHierarchicalInferenceBinary2021,gwastro-pop-YeungFlexibleProposalDistributions2026}.
Truncated Gaussian mixtures respect physical boundaries and reduce the smoothing bias that otherwise obscures
narrow features near zero spin or eccentricity \cite{gwastro-pop-HussainLivingEdgeTesting2025}.
Scaling these density estimates to high dimension has been difficult.
Some applications retain only mass and redshift. Recent fits also retain spin magnitudes and tilts, dropping (averaging)
over the remaining two degrees of freedom \cite{gwastro-pop-DeSantiPopulationSamples2026}.
The second approach approximates the likelihood directly from its evaluations.
The Rapid Iterative FiTting (RIFT) algorithm natively constructs a continuous marginal likelihood over intrinsic
parameters through Monte Carlo quadrature and iterative fitting
\cite{gwastro-PENR-RIFT,gwastro-RIFT-Update,gwastro-RIFT_FinerNet}.
Compact Gaussian, or normal-approximate likelihood (NAL), summaries provide a further compression when appropriate
\cite{gwastro-mergers-GaussianLikelihoods-Delfavero2021,gwastro-mergers-GaussianLikelihoods-Delfavero2022,gwastro-mergers-GaussianLikelihoods-LowLatency-Yelikar2023}.
Despite its potential, the direct RIFT likelihood approach has seen sparse use in hierarchical inference, primarily
for binary neutron star equation-of-state inference \cite{gwastro-PopulationReconstruct-EOSStack-Wysocki2019}.
A technical limitation has restricted broader use: RIFT's conventional marginal likelihood is expressed in
detector-frame masses and integrates out luminosity distance.
Population and cosmology analyses require source-frame masses, related by $m_{i,z}=(1+z)m_i$, and the joint
distance dependence needed to infer population trends versus source frame parameters and/or redshift.

In this paper, we develop complementary routes to reusable event likelihoods.
We first reconstruct likelihood shapes from externally reported joint posteriors -- a procedure which can be applied to
any code's output, not just RIFT. %
Reapplying the fiducial prior to our recovered fit, we can immediately validate our reconstructed likelihood.
We can also use RIFT to obtain new information where posterior-only fits are insufficient, such as when an event's
posterior samples are in tension with a (narrow and/or range-limited) population model.

Our approach addresses key limitations of previous likelihood estimation techniques.  An approach based solely on (re)computing RIFT
likelihoods over a distance grid (further advanced in this paper) can incur substantial added compute and operations,
relative to the well-tuned
conventional RIFT approach. Leveraging existing posteriors dramatically decreases the cost needed to model the bulk
of the posterior.  Conversely, an approach based solely on leveraging existing posteriors can easily founder on (a) the
high model dimension and (b) outliers.  These approaches can break down when trying to capture high-dimensional
posteriors or properly characterize rare configurations poorly sampled by the original analysis, often due to
the choice of reference prior.
Perhaps most critically, our method allows users to correctly estimate the likelihood in regions of very low probability under the fiducial posterior.  Such likelihoods are necessary when performing population inference using a model with very
restrictive assumptions (e.g., exactly zero spin) applied to events with significant tension with those same assumptions
(e.g., overwhelming evidence for spin) -- and as such are vital to correctly treat extreme outliers without artificially
distorting their consistency with these extreme hypotheses.

This paper is organized as follows.
Section~\ref{sec:methods} reviews RIFT and its distance export, likelihood estimation by reweighting, and population inference.
Section~\ref{sec:reweight_results} gives recovery examples for GW150914~\cite{DiscoveryPaper} and GW241011~\cite{LIGO-O4-GW241011}, followed by catalog recovery tests.
Section~\ref{sec:population_applications} applies the likelihoods to merger channels and catalog population inference.
We conclude in Section~\ref{sec:conclude}.
The companion Release Supplement (\texttt{paper2\_release\_supplement.tex} in the same manuscript submission) gives the fit construction and validation details.
It documents the likelihood-fit archive~\cite{gw-event-likelihood-fits-v1} and the distance-prior and reconstruction products added in release v1.2.0~\cite{gw-event-likelihood-fits-v1-2,gw-event-likelihood-fits-companions-v1-2}.

\section{Methods}
\label{sec:methods}
\subsection{RIFT essentials and distance export}
\label{sec:review}

A coalescing compact binary is described by intrinsic and extrinsic parameters.
The intrinsic parameters fix the trajectory through inspiral and merger, modulo spacetime symmetries.
For a quasicircular binary, they are the detector-frame masses $m_{i,z}$ (in solar mass units), spins, and any parameters describing the matter in the system.
Eccentric orbits also require eccentricity and mean anomaly.
Seven extrinsic parameters specify the binary's spacetime location and orientation, reflecting the symmetries of flat spacetime.
The dimensionless Cartesian spin components $\chi_{i,x},\chi_{i,y},\chi_{i,z}$ use a frame with $\hat{\mathbf{z}}=\hat{\mathbf{L}}$ and are specified at the orbital frequency near the start of the modeled signal (e.g., $\simeq 10 \unit{Hz}$).
We denote the intrinsic parameters by $\bm\lambda$ and the extrinsic parameters by $\bm\theta$.

RIFT interprets gravitational-wave data $d$ by comparing them with predicted signals $h(\bm{\lambda},\bm\theta)$ in two alternating stages.
The first stage computes the marginal likelihood
\begin{equation}
 \label{eq:rift_marginal}
 {\cal L}\response{({\bm \lambda})}\equiv\int  {\cal L}_{\rm full}(\bm{\lambda} ,\bm\theta )p(\bm\theta )d\bm\theta
\end{equation}
by integrating the network likelihood ${\cal L}_{\rm full}(\bm\lambda,\bm\theta)$ against the extrinsic prior $p(\bm\theta)$.
The network likelihood includes the detector response~\cite{gwastro-PE-AlternativeArchitectures,gwastro-PENR-RIFT}.
The code evaluates the integral in parallel across candidate intrinsic points $\bm\lambda_\alpha$.
We call this stage Integrate Likelihood Extrinsic (ILE).
The second stage, Construct Intrinsic Posterior (CIP), interpolates the accumulated evaluations $({\bm\lambda}_\alpha,{\cal L}_\alpha)$ from all completed iterations to approximate ${\cal L}({\bm\lambda})$.
It uses this approximation to estimate the detector-frame posterior,
\begin{equation}
\label{eq:post}
p_{\rm post}=\frac{{\cal L}(\bm{\lambda} )p(\bm{\lambda})}{\int d\bm{\lambda} {\cal L}(\bm{\lambda} ) p(\bm{\lambda} )},
\end{equation}
where $p(\bm\lambda)$ is the intrinsic prior, including the priors on mass and spin.

After the iterations, a final ILE pass repeats the extrinsic integral at each posterior intrinsic draw $\lambda_k$.
It resamples a fixed number of extrinsic draws $\theta_{k,p}$ from the weighted Monte Carlo points for that integral.
Together the pairs $(\lambda_k,\theta_{k,p})$ sample the joint posterior.
Derived quantities such as the source-frame masses $m_i$ are computed for each pair.

We summarize the notation and estimators used in the remainder of this paper: the Monte Carlo evaluation of
the marginal likelihood (Section \ref{sec:sub:Lmarg}) and the interpolation of $\lnLmarg$ used to produce posterior
distributions (Section \ref{sec:sub:CIP}).  For a complete review of the RIFT likelihood, including its harmonic-mode
factorization, waveform and calibration interfaces, integrator portfolio, and operating-point choices, see
\citet{gwastro-RIFT-Update,gwastro-RIFT_FinerNet} and the companion paper \citet{gwastro-RIFT-roboto-core}.

\subsubsection{Evaluating the marginalized likelihood}
\label{sec:sub:Lmarg}
RIFT estimates the marginal likelihood from $N$ adaptive Monte Carlo draws $\bm\theta_k$.
The weights correct for the extrinsic proposal $p_s(\bm\theta)$:
\begin{align}
\label{eq:lnL:MonteCarlo}
{\cal L}(\bm\lambda) \simeq \frac{1}{N} \sum_k {\cal L}_{\rm full}(\bm\lambda,\theta_k) p(\bm\theta_k)/p_s(\bm\theta_k)
\end{align}
RIFT offers several adaptive Monte Carlo methods for this integral and others~\cite{gwastro-RIFT-Update}.
In the original sampler~\cite{gwastro-PE-AlternativeArchitectures} and a GPU-accelerated variant~\cite{gwastro-RIFT-Update}, the proposal $p_s$ is a product of one-dimensional densities, as in standard adaptive Cartesian integrators~\cite{Lepage:1980dq,2021JCoPh.43910386L,book-mm-NumericalRecipies}.
After a large block of evaluations, the sampler can adjust each density to sample regions that contribute most to the integral.
Another implementation uses a Gaussian mixture to propose draws in a user-selected subset of dimensions.
It was particularly useful for very high-amplitude sources whose intrinsic parameters are tightly localized.
Other options include normalizing flows, portfolios that combine integrator configurations, and oracles that target sampling regions without a Markov chain, for example by hill climbing~\cite{gwastro-RIFT_FinerNet}.
Nearly all current RIFT calculations use the adaptive volume (AV) integrator because it balances high efficiency and reliability for a
wide variety of problems~\cite{gwastro-RIFT_FinerNet,gw-astro-mergers-VTiwariPE}.

\subsubsection{Likelihood interpolation and posterior distributions}
\label{sec:sub:CIP}
RIFT can interpolate ${\cal L}$ across the scattered evaluations $(\lambda_\alpha,{\cal L}_\alpha)$ with either Gaussian-process regression or random forests.
We recommend random forests for most production work because Gaussian processes require more tuning and are expensive to train and evaluate.
RIFT draws from the intrinsic posterior in two steps.
First, the same adaptive Monte Carlo scheme evaluates $\int d{\bm \lambda} \hat{\cal L}_{\rm marg} p({\bm \lambda})$ using the interpolated likelihood $\hat{\cal L}_{\rm marg}$.
This produces intrinsic points ${\bm \lambda}_k$ with weights $w_k= \hat{\cal L}_{\rm marg} p(\lambda)/p_s(\lambda)$, where $p_s(\lambda)$ is the intrinsic proposal.
Second, RIFT resamples those points in proportion to their weights.
The posterior is generated by integrating the interpolated likelihood against the prior and then fairly drawing from the weighted samples.

\subsubsection{Retaining distance in the likelihood}
\label{sec:distance}
Normally, RIFT's ILE integrates out distance: if $\theta=(y,d_L)$ and the joint prior is  $p(y)p(d_L)$, then the
marginal likelihood versus intrinsic parameters $\lambda$ and known distance $d_L$ is
\begin{equation}
 \widetilde{\cal L}(\lambda,d_L)=\int {\cal L}_{\rm full}(\lambda,y,d_L)\,p(y)\,dy.
 \label{eq:rift_distance}
\end{equation}
With a sufficiently dense grid over $(\lambda,d_L)$, we interpolate the joint likelihood and include the distance prior to reconstruct the posterior. We use the RIFT interpolation and sampling procedure of Ref.~\cite{gwastro-RIFT-Update}.
Integrating $\widetilde{\mathcal L}(\lambda,d_L)$ over distance with the prior $p(d_L)$ recovers the RIFT marginal likelihood $\mathcal L(\lambda)$. Integrating $\mathcal L(\lambda)$ over the intrinsic prior $p(\lambda)$ then gives the single-event evidence.
We accumulate the likelihood evaluations at the end of a customary RIFT analysis.
We choose several values of $d_L$ spanning the posterior to cover the relevant region of $(\lambda,d_L)$.   Section~\ref{sec:augmentation_summary} discusses additional fixed-distance evaluations in regions favored by a population prior.

\begin{figure*}
  \centering
  \includegraphics[width=.50\textwidth]{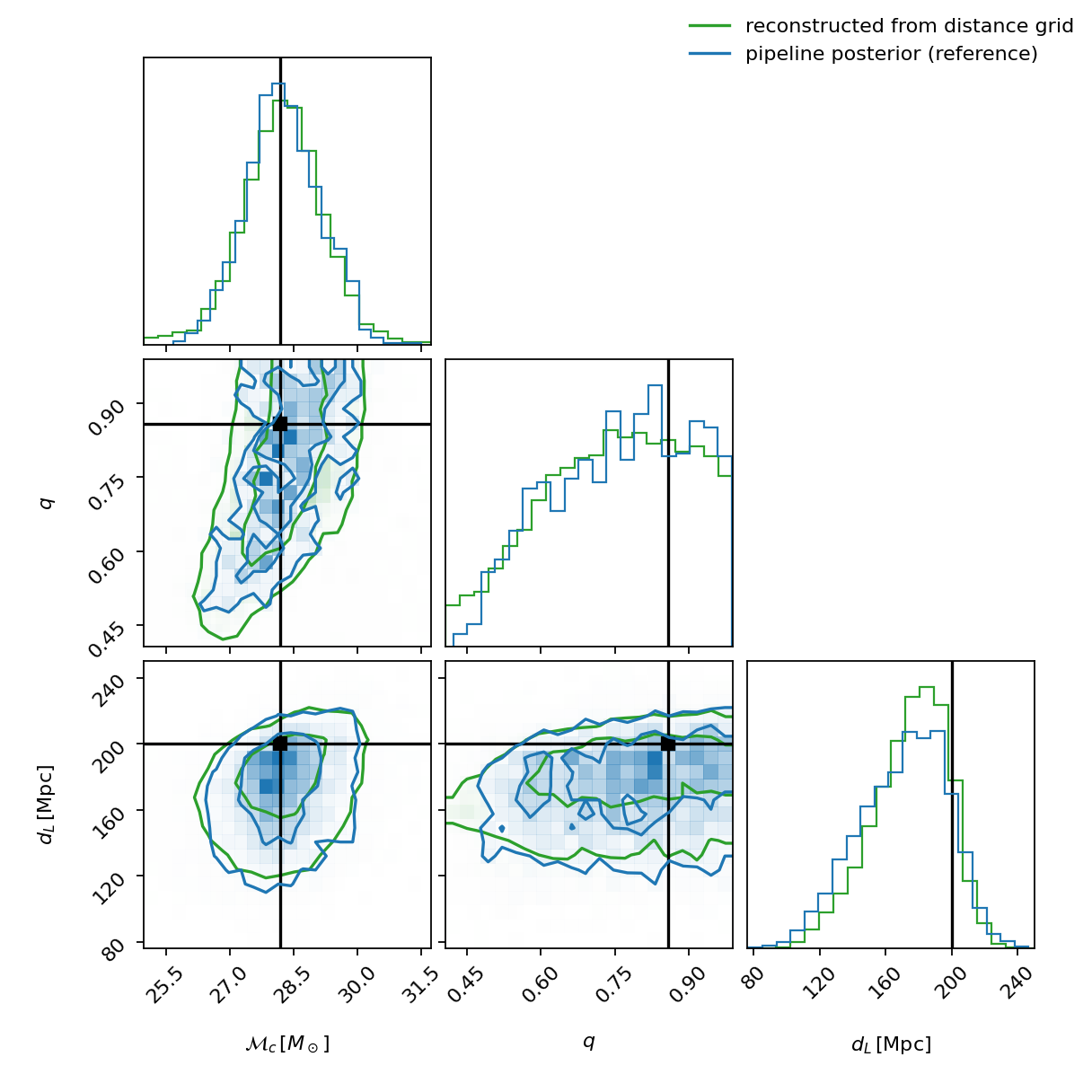}\hfill
  \raisebox{.0135\textwidth}{%
    \includegraphics[width=.488\textwidth]{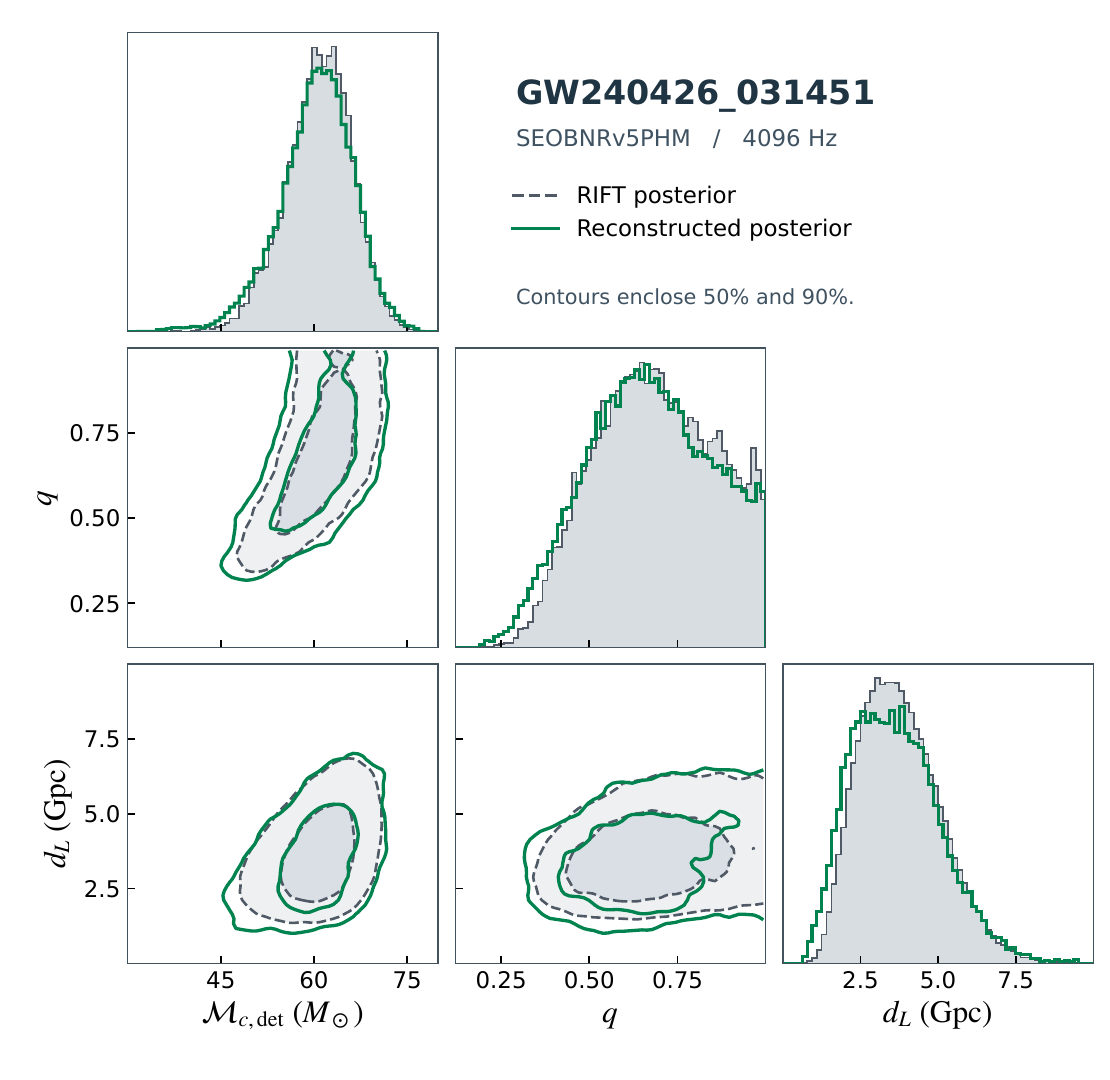}}
  \caption{\label{fig:distance_grid_e2e}\textbf{Posterior distributions reconstructed from distance-dependent likelihoods.}
    \emph{Left.} For a simulated signal in zero noise, we compare the posterior reconstructed from the likelihood as a function of distance at each intrinsic parameter point (green) with posterior samples from the same RIFT analysis (blue).
    The markers indicate the injected parameters. Both distributions use the same strain data and prior, so this comparison tests the reconstruction of the joint posterior from the distance grid.
    \emph{Right.} For \mbox{GW240426\_031451}~\cite{LIGO-O4b-CBC-catalog}, we compare posterior samples from a precessing \texttt{SEOBNRv5PHM} RIFT rerun~\cite{2023arXiv230318046R} (gray) with the posterior inferred from a differentiable fit to $\ln\mathcal{L}(\mathcal{M}_c,q,d_L)$ (green).
    This rerun reuses the H1 and L1 BayesWave power spectral densities (PSDs) from the 4096~Hz production RIFT analysis, available in the public GWTC-5.0 SEOBNRv5PHM data~\cite{LVK:GWTC5PE1}.
    The 8~s analysis uses frequencies up to 1792~Hz and fixes the calibration response at its nominal value.
    The fit uses one sampled distance at each of $\adxGridRows$ intrinsic parameter points.
    The Jensen--Shannon divergences between the reconstructed and reference marginal distributions are $\adxCosmoMc$, $\adxCosmoQ$ and $\adxCosmodL$~bits for $\mathcal{M}_c$, $q$ and $d_L$, respectively.%
    \llmfig}
\end{figure*}

Figure~\ref{fig:distance_grid_e2e} demonstrates distance export and posterior reconstruction within a complete RIFT analysis.
In practice, however, this brute-force approach incurs substantial cost: multiple times the cost needed to assemble the
posterior, in direct proportion to the number of distance evaluations required.  For this reason, rather than use
distance export alone, in this work we emphasize using it in conjunction with another technique: regeneration via
posterior samples.

\subsubsection{Augmenting a posterior-derived fit}
\label{sec:augmentation_summary}
A complete RIFT analysis supplies both the intrinsic fit and the distance-resolved evaluations.
For a fit reconstructed from an external posterior, additional fixed-distance RIFT evaluations can test or constrain the fit where a population prior gives weight to sparsely sampled regions.
The evaluations must match the target waveform, data, nuisance prior, and likelihood normalization.
A factored approximation preserves the RIFT intrinsic marginal if its distance factor averages to unity under the original distance prior at fixed intrinsic parameters. Matched fixed-distance evaluations test the shape of that factor.
A matched population calculation after augmentation remains pending.

\subsection{Likelihood estimation from posterior samples}
\label{sec:posterior_fits}

Unlike posterior samples, which can characterize any joint or marginal distribution from a single data product
$\{\bm\lambda_i\}$, we must regenerate a marginal likelihood $\tilde{\cal L}_e(x)$  depending on both (a) the space (submanifold) of
parameters $x$ which we want to use, and critically (b) on our choices for marginalizing over the remaining
parameters.
For example, a fit in masses and effective spin averages over the individual spin configurations consistent with each
value of $\chi_{\rm eff}$.  Critically, this averaged data product is only compatible with population models which make
the same assumptions about the suppressed degrees of freedom (in this example, the remaining spin degrees of freedom).

To establish notation, for event $e$, let $\bm\lambda_i = (x_i,y_i)$ be joint posterior samples from a reference
parameter-estimation (PE) analysis with known prior $p_{0,e}(x,y)$, waveform model and prior limits, without loss of
generality allowing for weighted samples $v_i$ with $\sum_i v_i=1$.
For $S$ equally weighted samples, $v_i=1/S$.
The marginal likelihood associated with this decomposition using the fiducial PE prior for suppressed dimensions would
be
\begin{equation}
 \widetilde{\cal L}_e(x)=\int {\cal L}_{\rm full}(x,y)\,p_{0,e}(y\mid x)\,dy .
 \label{eq:posterior_fit_target_main}
\end{equation}
Because the posterior samples are drawn from $p_e(x\mid d_e)\propto\widetilde{\cal L}_e(x)\,p_{0,e}(x)$,
a continuous fit $\widehat p_e$ to the posterior yields a quantity proportional to the marginal likelihood, up to an
overall event-dependent constant $c_e$:
\begin{equation}
 \ln\widetilde{\cal L}_{{\rm fit},e}(x)=\ln\widehat p_e(x\mid d_e)-\ln p_{0,e}(x)+c_e .
 \label{eq:posterior_fit_fullspin}
\end{equation}
Direct marginal likelihood evaluations can set this scale, as well as  validate the fit (Sec.~\ref{sec:augmentation_summary}).

The division in Eq.~\eqref{eq:posterior_fit_fullspin} is the continuous counterpart of dividing posterior-sample weights by the PE prior in hierarchical analyses~\cite{LIGO-P1600187-Farr-SelectionBiasaAndMonteCarlo,ThraneTalbot2019}.
Continuous density estimates of GW posteriors have used kernels, Gaussian processes and Gaussian mixtures~\cite{2015PhRvD..91d3002L,gwastro-pe-DelPozzoDirichletProcessGaussian2018,gwastro-pe-DEmilioDensityEstimationGaussian2021,gwastro-pop-GolombHierarchicalInferenceBinary2021,gwastro-pop-YeungFlexibleProposalDistributions2026}.
Following Ref.~\cite{gwastro-mergers-GaussianLikelihoods-Delfavero2021}, we construct $\widehat p_e$ from the samples and divide by the known prior.
For the full-spin reference analyses described here, the prior is uniform in detector-frame component masses and spin magnitudes, with isotropic spin directions and the original analysis bounds.
In the Release Supplement, we provide more detail about the necessary construction, including the factors associated
with changing coordinates.

\subsubsection{Choice of fit parameters}
\label{sec:posterior_fit_families}

The choice of fit depends on which distributions the population model will vary.
\begin{enumerate}
 \item For a fixed redshift distribution, we fit the likelihood as a function of the masses and effective spin, $(\mathcal M_{c,\mathrm{src}},\eta,\chi_{\rm eff})$, integrating over redshift as described in Sec.~\ref{sec:posterior_fit_aligned}.
 \item To infer redshift evolution jointly with the mass and effective-spin distributions, we include redshift $z$ as a fourth parameter (Sec.~\ref{sec:posterior_fit_aligned_z}).
 \item To vary the distributions of the individual spin magnitudes and directions, we fit both spin vectors jointly with masses and redshift (Sec.~\ref{sec:fullspin_reconstruction}).
\end{enumerate}
For precessing PE, the first two fits average over spin configurations consistent with the same $\chi_{\rm eff}$.
Only the third allows a population model to change their relative weights.

All three fits use mixtures, but the quantity fitted differs.
In the first case we usually reweight the samples before fitting, so the mixture estimates the redshift-integrated likelihood up to normalization.
In the other two cases we fit the posterior with the original sample weights and then divide by the marginal PE prior $p_{0,e}(x)$ using Eq.~\eqref{eq:posterior_fit_fullspin}.
Section~\ref{sec:posterior_fit_gw150914} applies all three to GW150914.
The Release Supplement gives the component densities and fitting objectives for all three families and describes an eccentric variant of the second family.

\subsubsection{Masses and aligned spin}
\label{sec:posterior_fit_aligned}

We want a density estimator that applies without event-specific choices to posteriors of very different shape, from well-measured low-mass binaries to broad high-mass ones.
We therefore use mixture models whose size can grow with the information in the samples~\cite{mm-stat-McLachlanFiniteMixtureModels2000}.
The first family uses $s=(\mathcal M_{c,\mathrm{src}},\eta,\chi_{\rm eff})$.
Here $\mathcal M_{c,\mathrm{src}}$ is the source-frame chirp mass, $\eta=m_1m_2/(m_1+m_2)^2$ is the symmetric mass ratio, and $\chi_{\rm eff}$ is the effective spin~\cite{Damour:2001,2008PhRvD..78d4021R,gwastro-mergers-AjithInspiralMergerRingdownAligned2011}.
We integrate over the redshifts allowed by the original analysis, weighting by $\rho(z)\propto(dV_c/dz)/(1+z)$, where $V_c$ is comoving volume.

\paragraph*{Bounded components.}
We use $K$ components of the form
\[
 g_k(s;\theta_k)=\frac{e^{a_k\eta+b_k\eta^2}}{A_k}\,
 {\cal N}_2\!\left((\mathcal M_{c,\mathrm{src}},\chi_{\rm eff});c_k+B_k\eta,C_k\right),
\]
where $A_k$ normalizes the first factor over the allowed range of $\eta$.
For $b_k<0$ this is a truncated Gaussian~\cite{gwastro-pop-HussainLivingEdgeTesting2025}.
(The component is normalizable even for $b_k>0$ because $0<\eta\leq 1/4$.)
We apply the remaining physical and analysis bounds to the mixture.

\paragraph*{Mixture.}
The component weights satisfy $\alpha_k\geq0$ and $\sum_k\alpha_k=1$.
For samples $s_i$ with normalized weights $w_i$, the parameters $\Theta=\{\alpha_k,\theta_k\}$ minimize
\begin{equation}
 \Phi_K(\Theta)=-\sum_i w_i\log\!\left[
 \sum_{k=1}^{K}\alpha_k\,g_k(s_i;\theta_k)\right].
 \label{eq:posterior_fit_em}
\end{equation}
This is weighted maximum likelihood, solved with the expectation--maximization (EM) algorithm~\cite{mm-stat-DempsterEM1977}.

For this fit we take $w_i\propto v_i\,\rho(z_i)/p_{0,e}(s_i,z_i)$, with the PE prior expressed in $(s,z)$.
Dividing by the joint prior removes the original weighting in both $s$ and $z$.
The factor $\rho(z_i)$ then specifies how much each redshift contributes when we fit only $s_i$.
The resulting mixture estimates the shape of the likelihood integrated over redshift within the original analysis bounds.

If a few samples dominate these weights, we use a forward fit.
We still replace the redshift prior and remove the detector-to-source mass Jacobian in the sample weights.
We account for the remaining mass and spin prior by multiplying the trial likelihood by this prior and normalizing the resulting density in the fitting objective (Release Supplement).

\paragraph*{Model size and validation.}
We compare each reconstruction with samples of the supplied posterior.
We compare the number of fitted parameters with the effective sample size
\[
 n_{\rm ESS}=\frac{(\sum_i w_i)^2}{\sum_i w_i^2}
 =\frac{1}{\sum_i w_i^2},
\]
where the last equality uses $\sum_i w_i=1$.
We measure agreement between the one-dimensional marginals of the reconstruction and the reference samples using Jensen--Shannon (JS) divergence in bits~\cite{mm-stat-LinJensenShannon1991}.
When we fit a subset of the posterior samples, we use the remaining samples for this comparison.
The full-spin and projected aligned-spin results in the bulk comparison cover the GWTC-5.0 population sample~\cite{LIGO-O4b-CBC-pop}.

\subsubsection{Masses, aligned spin and redshift}
\label{sec:posterior_fit_aligned_z}

Including redshift in the fit, $x=(\mathcal M_{c,\mathrm{src}},\eta,\chi_{\rm eff},z)$, allows us to change the redshift distribution without refitting the event.
The inspiral phase tightly constrains the detector-frame chirp mass $\mathcal M_{c,\mathrm{det}}=(1+z)\mathcal M_{c,\mathrm{src}}$~\cite{CutlerFlanagan:1994}.
Consequently, a narrow range of detector-frame chirp masses traces a curved ridge in $(\mathcal M_{c,\mathrm{src}},z)$.
We fit in $(\mathcal M_{c,\mathrm{det}},\delta,\chi_{\rm eff},\ln z)$, with $\delta=\sqrt{1-4\eta}$, so that the mixture need not follow this curvature.
The Jacobian is $|\partial(\mathcal M_{c,\mathrm{det}},\delta,\ln z)/\partial(\mathcal M_{c,\mathrm{src}},\eta,z)|=2(1+z)/(z\delta)$.
Each fit coordinate is standardized by subtracting its weighted sample mean and dividing by its weighted standard deviation.
At fixed mass ratio and effective spin, component $k$ has the conditional distribution
\[
 (\mathcal M_{c,\mathrm{det}},\ln z)\mid\delta,\chi_{\rm eff},k
 \sim {\cal N}_2\!\left(c_k+B_k
 \begin{pmatrix}\delta\\ \chi_{\rm eff}\end{pmatrix},\Sigma_k\right).
\]
The marginal density in $(\delta,\chi_{\rm eff})$ is proportional to an exponential quadratic times the conditional effective-spin prior $\pi_{0,e}(\chi_{\rm eff}\mid q)$.
The component-spin prior induces this density at fixed mass ratio $q=m_2/m_1$~\cite{gwastro-pe-CallisterThesaurusPriors2021}.

Near the limits of $\chi_{\rm eff}$, the PE spin prior can become arbitrarily small.
Dividing an independently fitted posterior by this prior would amplify small fitting errors.
We fit the posterior by EM with $w_i=v_i$ in Eq.~\eqref{eq:posterior_fit_em}.
The common spin-prior factor then cancels analytically in Eq.~\eqref{eq:posterior_fit_fullspin}.
We account separately for the coordinate Jacobian and the event's distance prior.
The released fits have at most eight components. We fit and test each model on disjoint subsets of the posterior samples.
The Release Supplement lists the collections and their held-out checks.

\subsubsection{Fully precessing spins and redshift}
\label{sec:fullspin_reconstruction}

Two binaries with the same $\chi_{\rm eff}$ can have different spin tilts and hence different precession signatures.
To retain this information we fit the joint posterior in
\begin{equation}
 x=(\mathcal M_{c,\mathrm{src}},\eta,
 s_{1x},s_{1y},s_{1z},s_{2x},s_{2y},s_{2z},z),
 \label{eq:posterior_fit_full_coordinates}
\end{equation}
where $\boldsymbol s_j$ are the dimensionless spin vectors and $z$ is the redshift.
Neither transverse spin nor distance is marginalized.

\paragraph*{Coordinates.}
We transform the bounded mass ratio, aligned spin components and redshift so that Gaussian components can describe samples near their limits.
Table~\ref{tab:posterior_fit_chart} gives the map $r_i=F_e(x_i)$, including the separate treatment of the in-plane spin azimuth.
A bounded coordinate $\vartheta\in(\vartheta_{\min},\vartheta_{\max})$ is first rescaled to $\bar\vartheta=(\vartheta-\vartheta_{\min})/(\vartheta_{\max}-\vartheta_{\min})\in(0,1)$, then mapped by the logit function
\begin{equation}
 \operatorname{logit}\bar\vartheta=\ln\frac{\bar\vartheta}{1-\bar\vartheta},
 \label{eq:posterior_fit_logit}
\end{equation}
the inverse of the logistic function $\sigma(t)=1/(1+e^{-t})$.
An aligned spin uses the equivalent $\operatorname{atanh}(s_{jz}/a_{j,\max})$, where $a_{j,\max}$ is the spin-magnitude limit.
Both send the limits to $\pm\infty$, so a Gaussian in $r$ places no probability outside the coordinate limits of Table~\ref{tab:posterior_fit_chart}.
The limits $q_{\min},q_{\max},z_{\min},z_{\max}$ are those of event $e$'s analysis.
We impose the spin-magnitude bound and the remaining analysis cuts through $I_{S_e}$ in Eq.~\eqref{eq:posterior_fit_density}.

For the in-plane spins we isolate the combination that governs leading precession effects while keeping the information needed to recover each spin.
We form two linear combinations of the transverse spin vectors $\boldsymbol s_{j\perp}$.
With $\gamma_1=(1+q)^{-2}=(m_1/M)^2$ and $\gamma_2=q^2\gamma_1$,
\begin{align}
 T&=\gamma_1\boldsymbol s_{1\perp}+\gamma_2\boldsymbol s_{2\perp},\\
 U&=\frac{-\gamma_2\boldsymbol s_{1\perp}+\gamma_1\boldsymbol s_{2\perp}}
 {\sqrt{\gamma_1^2+\gamma_2^2}}.
 \label{eq:posterior_fit_transverse_chart}
\end{align}
The vector $T=\boldsymbol S_\perp/M^2$ is the total in-plane spin angular momentum in units of $M^2$, which controls the leading precession effects~\cite{ACST,1995PhRvD..52..821K}.
It is described by its magnitude $r_\perp=|T|$ and azimuth $\phi=\arg T$, and $U$ by its components $(U_\parallel,U_\perp)$ parallel and perpendicular to $T$.
The azimuth is measured from $\phi_0$, the weighted circular mean of the training samples~\cite{mm-stat-MardiaDirectionalStatistics1999}, so most samples lie far from the branch cut at $\pm\pi$.

\begin{table}
 \caption{\label{tab:posterior_fit_chart}Fit coordinates $r=F_e(x)$ for the full-spin reconstruction.
 A bar denotes a coordinate rescaled to $(0,1)$ using the bounds of the event analysis.
 The maximum spin magnitude of component $j$ is $a_{j,\max}$.}
 \begin{ruledtabular}
 \begin{tabular}{lll}
 Physical coordinate & Fit coordinate & Purpose\\
 \hline
 $\mathcal M_{c,\mathrm{src}}>0$ & $\ln\mathcal M_{c,\mathrm{src}}$ & positive\\
 $q\in(q_{\min},q_{\max})$ & $\operatorname{logit}\bar q$ & removes limits\\
 $s_{jz}\in(-a_{j,\max},a_{j,\max})$ & $\operatorname{atanh}(s_{jz}/a_{j,\max})$ & removes limits\\
 $T$, magnitude & $\ln r_\perp$ & positive\\
 $T$, azimuth & $\phi-\phi_0$ & period $2\pi$\\
 $U$ & $U_\parallel$, $U_\perp$ & residual\\
 $z\in(z_{\min},z_{\max})$ & $\operatorname{logit}\bar z$ & removes limits\\
 \end{tabular}
 \end{ruledtabular}
\end{table}

To express the fitted density $g(F_e(x))$ in physical coordinates, we multiply by the Jacobian
\begin{equation}
 \begin{split}
 |\det DF_e|={}&\frac{1}{\mathcal M_{c,\mathrm{src}}}\,
 \frac{(1+q)^3}{1-q}\,
 \frac{1}{(q_{\max}-q_{\min})\bar q(1-\bar q)}\\
 &{}\times\frac{\gamma_1^2+\gamma_2^2}{r_\perp^2}\,
 \frac{1}{(z_{\max}-z_{\min})\bar z(1-\bar z)}\\
 &{}\times\prod_{j=1}^{2}\frac{1}{a_{j,\max}(1-s_{jz}^2/a_{j,\max}^2)},
 \end{split}
 \label{eq:posterior_fit_jacobian}
\end{equation}
where $(1+q)^3/(1-q)=|dq/d\eta|$.
The fit coordinates are standardized as in Sec.~\ref{sec:posterior_fit_aligned_z}.

\paragraph*{Gaussian mixture.}
In standardized fit coordinates we model the posterior as a mixture of $K$ multivariate normal densities ${\cal N}_9(r;\mu_k,\Sigma_k)$, each with its own center $\mu_k$ and covariance $\Sigma_k$.
EM minimizes Eq.~\eqref{eq:posterior_fit_em} with these components and the posterior weights.

The azimuth $\phi$ requires one change.
A Gaussian on the real line assigns different density to $\phi$ and $\phi+2\pi$, which are the same physical point.
We evaluate the fitted mixture as a wrapped density~\cite{mm-stat-MardiaDirectionalStatistics1999} by summing its copies shifted by whole periods,
\begin{equation}
 g_\Theta(r)=\sum_{k=1}^{K}\alpha_k
 \sum_{n\in\mathbb Z}\mathcal N_9(r+2\pi n e_\phi;\mu_k,\Sigma_k),
 \label{eq:posterior_fit_wrapped}
\end{equation}
where $e_\phi$ is the unit vector along the azimuth coordinate.
The sum is normalized on one period and continuous across $\phi=\pm\pi$.
EM is run on the single branch $\phi-\phi_0\in[-\pi,\pi)$; the periodic sum is used for evaluation, tuning and sampling.

\paragraph*{Correction factor.}
Even with tens of Gaussian components, the fit can underestimate the posterior probability of some spin configurations and overestimate that of others.
Each additional Gaussian introduces $\fullSpinExamplePerComponent{}$ parameters.
We therefore estimate a multiplicative correction to the fitted density.

We train a classifier to distinguish two sets of samples, one from the original PE analysis and the other drawn from the fitted sum of Gaussians.
We assign equal total weight to the two sets of samples.
By Bayes' theorem, the odds that a sample at $x$ belongs to the first set are then the ratio of the PE posterior density to the fitted density, both evaluated in physical coordinates~\cite{mm-stat-SugiyamaDensityRatioEstimation2012,mm-stat-CranmerApproximatingLikelihoodRatios2015}.
We use boosted regression trees to estimate the log odds $R(x)$ and multiply the fitted density by $e^{R(x)}$,
\begin{align}
 R(x)&=R_{\rm base}+\nu\sum_{\ell=1}^{N_{\rm tr}}\mathcal T_\ell(\xi(x)),
 \label{eq:posterior_fit_correction}\\
 \widehat p_e(x\mid d_e)&=
 \frac{I_{S_e}(x)\,g_\Theta(F_e(x))\,|\det DF_e(x)|\,e^{R(x)}}{Z_e}.
 \label{eq:posterior_fit_density}
\end{align}
The factor $I_{S_e}(x)$ equals one for parameters allowed by the original PE analysis and zero elsewhere.
We choose $Z_e$ so that the corrected posterior integrates to unity over the allowed region.
We divide this posterior by the PE prior only after applying the correction, as in Eq.~\eqref{eq:posterior_fit_fullspin}.

We use gradient boosting with depth-two regression trees and shrinkage factor $\nu$~\cite{mm-stat-FriedmanGradientBoosting2001}.
The predictors $\xi$ are the fit coordinates, with the azimuth replaced by its sine and cosine, plus the spin magnitudes, $\chi_{\rm eff}$ and the precession spin $\chi_p$~\cite{gwastro-mergers-SchmidtTowardsModelsGeneric2015}.
The Release Supplement gives the training objective and the Monte Carlo estimate of $Z_e$.

\paragraph*{Model size and validation.}
The parameter count of this family can approach the information content of the training samples.
In $d=\fullSpinExampleDim{}$ dimensions each Gaussian carries $d$ means, $d(d+1)/2$ covariances and one weight, $\fullSpinExamplePerComponent{}$ parameters in all.
We fit the Gaussian components and the density correction to one subset of the PE samples.
We choose the number of components $K$ (up to 64) and trees $N_{\rm tr}$ by maximizing the weighted log density on a second subset, then test posterior recovery on a third.

In the full-spin fit, the constraint on detector-frame chirp mass $\mathcal M_{c,\mathrm{det}}=(1+z)\mathcal M_{c,\mathrm{src}}$ produces the known correlation between source-frame chirp mass and redshift.
At low chirp mass the inspiral phase tightly constrains combinations of detector-frame mass, mass ratio, and aligned spins.
The post-Newtonian phase coordinates $(\mu_1,\mu_2)$ follow these correlations~\cite{LeeMorisakiTagoshi2022,gwastro-RIFT-Update}.
When the full-spin mixture broadens a narrow detector-frame chirp-mass marginal, we test $(\mu_1,\mu_2)$ alongside a longer EM run in the original coordinates.
For GW240915\_105151 and GW240916\_184352~\cite{LIGO-O4b-CBC-catalog}, the phase coordinates give the best held-out detector-frame chirp-mass recovery among the tested fits.
Both fits give poorer source-frame mass and redshift recovery, so we assess the coordinate change jointly before adopting it.

\subsection{Population inference basics}
\label{sec:population_methods}

We use the hierarchical notation of Ref.~\cite{zeeshan2026assessingwaveformsystematicsparameter}.
Let $\mathcal{D}=\{d_j\}_{j=1}^{N}$ denote the event data and $\boldsymbol{\Lambda}$ the population parameters.
Here $\boldsymbol{\lambda}$ denotes the source parameters of the population model, including redshift.
For the aligned-distance representation these are $(m_1,m_2,\chi_{\rm eff},z)$, with source-frame component masses.
We obtain the event likelihood $\ell_j(\boldsymbol{\lambda})$ by averaging over the remaining parameters with their original conditional prior.

The hyperposterior and Poisson-process likelihood are
\begin{align}
 p(\boldsymbol{\Lambda}\mid\mathcal{D})
 &=\frac{p(\boldsymbol{\Lambda})p(\mathcal{D}\mid\boldsymbol{\Lambda})}{p(\mathcal{D})},
 \label{eq:population_posterior}\\
 \mathcal{L}(\boldsymbol{\Lambda})
 &\propto e^{-\mu(\boldsymbol{\Lambda})}\prod_{j=1}^{N}
 \int\ell_j(\boldsymbol{\lambda})\,
 \boldsymbol{\rho}(\boldsymbol{\lambda}\mid\boldsymbol{\Lambda})
 \sqrt{g_{\boldsymbol{\lambda}}}\,d\boldsymbol{\lambda}.
 \label{eq:population_poisson}
\end{align}
The source-frame merger-rate density is $\boldsymbol{\rho}$.
For an observing time $T_{\rm obs}$, the comoving volume element and the conversion to source time give
\begin{equation}
 \sqrt{g_{\boldsymbol{\lambda}}}\,d\boldsymbol{\lambda}
 =T_{\rm obs}\frac{dV_c}{dz}\frac{dz}{1+z}\,
 dm_1\,dm_2\,d\chi_{\rm eff}.
 \label{eq:population_measure}
\end{equation}
If we retain additional spin or eccentricity parameters, we also integrate over them.
The expected number of detections is
\begin{equation}
 \mu(\boldsymbol{\Lambda})=
 \int P_{\rm det}(\boldsymbol{\lambda})\,
 \boldsymbol{\rho}(\boldsymbol{\lambda}\mid\boldsymbol{\Lambda})
 \sqrt{g_{\boldsymbol{\lambda}}}\,d\boldsymbol{\lambda},
 \label{eq:population_selection}
\end{equation}
where $P_{\rm det}$ describes the same detection rule used to select the event sample.
At fixed $\boldsymbol{\lambda}$, we average $P_{\rm det}$ over the omitted parameters using the same conditional prior as in the event likelihood.
A fit that averages over spin components in this way cannot describe a population that changes their distribution at fixed $\boldsymbol{\lambda}$.
Our diagnostic studies estimate this integral with the public GWTC-4.0 sensitivity injections~\cite{GWTCFourSensitivity,essick2025compactbinarycoalescencesensitivity}.
Changing the event FAR threshold also changes the injection selection.

For PE results generated under the reference prior $p(\boldsymbol{\lambda})$,
\begin{equation}
 \ell_j(\boldsymbol{\lambda})\equiv p(d_j\mid\boldsymbol{\lambda})
 \propto\frac{p(\boldsymbol{\lambda}\mid d_j)}{p(\boldsymbol{\lambda})}.
 \label{eq:population_event_likelihood}
\end{equation}
This is the same prior-removal identity as Eq.~\eqref{eq:posterior_fit_fullspin}.
Because different input catalogs adopt different priors (particularly in distance), we do not exhaustively describe the
prior choices adopted, relying on paper and data release documentation associated with our inputs to provide full
details.  Most commonly, however,
 a detector-frame component-mass prior with a distance-squared density contributes $(1+z)^2D_L^2\,dD_L/dz$ in source
 masses and redshift, up to an overall constant; by contrast, a source-time comoving-volume distance prior instead contributes $(1+z)^2(dV_c/dz)/(1+z)$, up to its normalization.

Writing $\boldsymbol{\rho}=R_0 f$ separates the rate amplitude from the shape parameters.
Define $I_j=\int\ell_j f\sqrt{g_{\boldsymbol{\lambda}}}\,d\boldsymbol{\lambda}$ and $\alpha=\int P_{\rm det}f\sqrt{g_{\boldsymbol{\lambda}}}\,d\boldsymbol{\lambda}$.
Profiling over $R_0$ gives the shape log-likelihood
\begin{equation}
 \ln\mathcal{L}_{\rm shape}
 =\sum_{j=1}^{N}\ln I_j-N\ln\alpha+\mathrm{constant}.
 \label{eq:population_profile}
\end{equation}
The power-law rate $R(z)\propto(1+z)^\kappa$ supplies the variable redshift factor once; the source-time volume factor is already in Eq.~\eqref{eq:population_measure}.
The matched PE and analytic-fit calculations use identical $f$, hyperpriors, selection and source choices.
Their event integrations differ only in the likelihood representation.
Finite PE information, integration noise and hyperposterior sampling error remain distinct uncertainty sources.

Population reweighting also tests a different part of a likelihood than recovery under its original event prior.
For fixed population parameters $\Lambda$, the posterior for the event parameters $x$ is
\begin{equation}
 p(x\mid D,\Lambda)\propto \widetilde{\cal L}(x)\,p(x\mid\Lambda)
 \propto p_0(x\mid D)\,\frac{p(x\mid\Lambda)}{p_0(x)}.
 \label{eq:population_event_reweight}
\end{equation}
The population density $p(x\mid\Lambda)$ includes the source-frame volume and time factors in the chosen coordinates.
At fixed $\Lambda$, the catalog selection factor is independent of $x$ and cancels from this normalized event distribution.
A population model can therefore emphasize a distance tail carrying little probability under the original prior.
Small coherent distance offsets can accumulate in population inference, as demonstrated for waveform comparisons by Ref.~\cite{zeeshan2026assessingwaveformsystematicsparameter}.

\section{Results }\label{sec:reweight_results}

\subsection{Recovery examples: GW150914 and GW241011}
\label{sec:posterior_fit_gw150914}

\begin{figure*}[t]
 \centering
 \raisebox{.013\textwidth}{%
   \includegraphics[width=.475\textwidth]{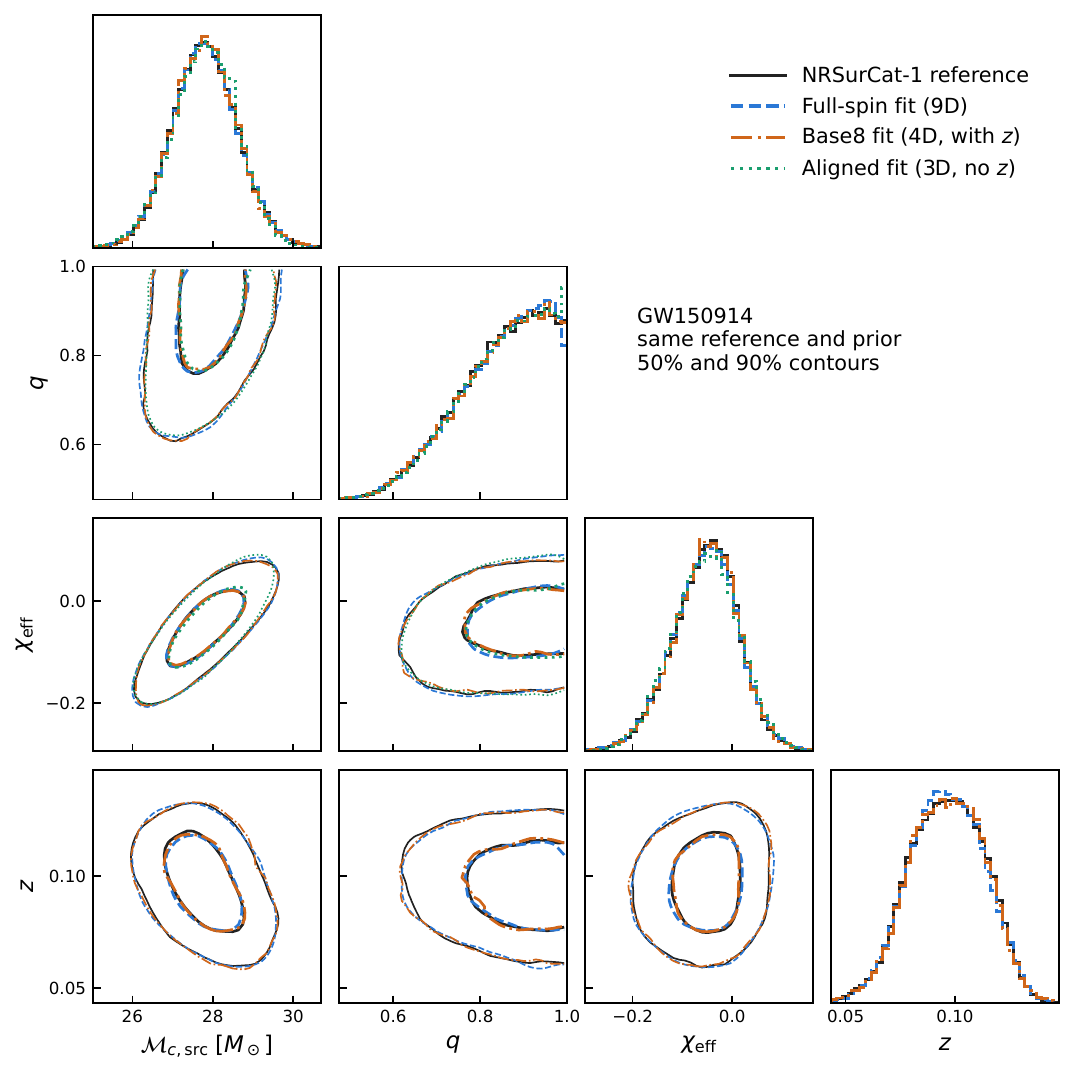}}%
 \hfill
 \includegraphics[width=.505\textwidth,trim=9bp 11bp 2bp 4bp,clip]{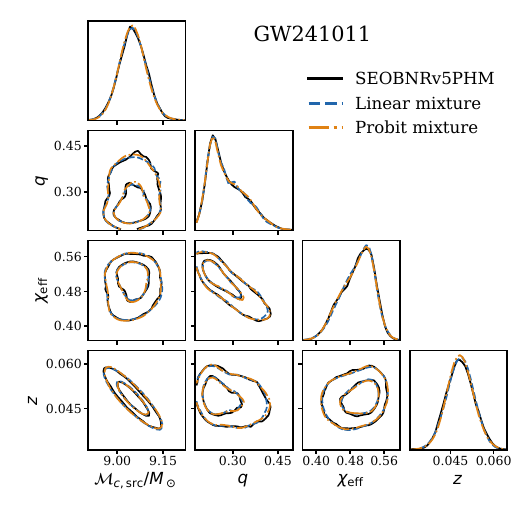}
 \caption{\label{fig:gw150914_fullspin_recovery}\textbf{Reconstructed and reference posteriors for GW150914 and GW241011.}
 Diagonal panels show marginal densities. Contours enclose 50\% and 90\% of the posterior probability.
 \emph{Left.} For GW150914, we compare the NRSurCat-1 NRSur7dq4 posterior~\cite{gwastro-mergers-TousifGWTC3,NRSurCat1-data} and its reconstructions under a common prior.
 Within the original analysis bounds, we use uniform source-frame component masses, the original conditional spin prior $p(\chi_{\rm eff}\mid q)$ and $\rho(z)\propto(dV_c/dz)/(1+z)$.
 We evaluate the original distance prior, uniform in comoving volume per unit source time, at the same luminosity distance in both cosmologies (Release Supplement).
 The four-dimensional Base8 fit is the mixture of Sec.~\ref{sec:posterior_fit_aligned_z}, with up to eight components.
 The green curve uses the fit integrated over redshift.
 \emph{Right.} For GW241011, we compare fits under the original prior with SEOBNRv5PHM samples from GWTC-5.0 withheld from fitting~\cite{LIGO-O4-GW241011,LVK:GWTC5PE1}. \llmfig}
\end{figure*}

Figure  \ref{fig:gw150914_fullspin_recovery}  demonstrates likelihood reconstruction and validation with concrete
examples for two events: GW150914 (with NRSur7dq4
~\cite{2019PhRvR...1c3015V,gwastro-mergers-TousifGWTC3,NRSurCat1-data}) and GW241011 (with SEOBNRv5PHM \cite{LIGO-O4b-CBC-methods,LVK:GWTC5PE1}).  For each, we compare underlying PE samples (shown in black) with
results derived from (one of our) marginal likelihood approximations.
Unlike posterior samples, where one data product can be re-represented in different coordinate systems, each marginal
likelihood involving different subsets of coordinates is a different data product.   For this reason, for GW150914 we
show posterior sample recovery derived from multiple different marginal likelihood models: one including all intrinsic
parameters and distance (blue); one including only masses, aligned spin, and distance (orange), and one including only
$\mc,\eta,\chi_{\rm eff}$.
In the right panel by contrast, we demonstrate good agreement for seven-dimensional recovery with the spin azimuths marginalized using two marginal
likelihood representations that adopt different underlying coordinate systems to perform the reconstruction: linear
coordinates (boundary-unaware) and probit coordinates (boundary-aware).
For GW150914 we adopt the common prior specified in Fig.~\ref{fig:gw150914_fullspin_recovery}. For GW241011 we retain the original analysis prior.

\subsection{Recovery of externally reported posteriors}
\label{sec:posterior_fit_recovery}

\begin{figure}[t]
 \centering
 \includegraphics[width=\columnwidth]{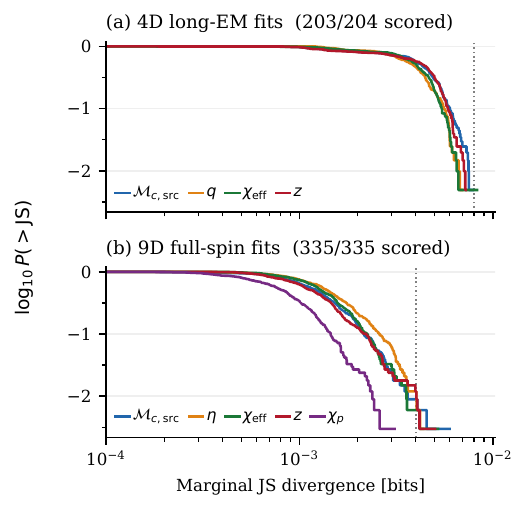}
 \caption{\label{fig:posterior_fit_js_cdf}\textbf{Recovery of marginal posterior distributions under the original PE prior.}
 For each parameter, the ordinate gives the base-ten logarithm of the fraction of events whose Jensen--Shannon (JS) divergence exceeds the horizontal-axis value.
 We compare each fit with PE samples withheld from fitting.
 The upper panel shows four-dimensional fits with extended expectation--maximization iterations.
 The lower panel combines nine-dimensional full-spin fits from the GWTC-5.0 population sample and the GWTC-6.0 Bilby IMRPhenomXPHM-SpinTaylor analyses.
 The curves end at the largest measured divergence for each parameter.
 Dotted lines indicate the thresholds for individual review.
 The panels use different event selections. The 4D and GWTC-5.0 fits include public waveform replacements for events with limited intrinsic sampling or poor transverse-spin recovery at low mass.
 \llmfig}
\end{figure}

We compare recovered marginal posteriors with held-out samples under
the same prior. Figure~\ref{fig:posterior_fit_js_cdf} shows the fraction of events with measured Jensen--Shannon (JS) divergences above each threshold, as in
Ref.~\cite{Malagon2026JS}. We include redshift in each panel. Table~\ref{tab:posterior_native_cdf} in Appendix~\ref{app:native_recovery_scores} summarizes the same scores.
The full-spin curves combine all \postBulkPopulationNine{} events in the
GWTC-5.0 population sample~\cite{LIGO-O4b-CBC-pop} with the GWTC-6.0
Bilby IMRPhenomXPHM-SpinTaylor fits from the
\href{https://doi.org/10.5281/zenodo.24406113}{versioned PE release}.
Each event contributes equally to its curve.
The four-dimensional recovery test uses fits with a larger EM iteration limit.
Each panel uses held-out samples from the corresponding waveform analysis.
The Release Supplement describes the fits used for population inference and the four-dimensional fits available in Ref.~\cite{gw-event-likelihood-fits-v1}.

\section{Population applications}
\label{sec:population_applications}

Likelihood approximations can reproduce the bulk of a single-event parameter-estimation (PE) posterior and still differ
substantially elsewhere, in regions with few to no posterior samples provided in a fiducial analysis.
If an astrophysical population model  emphasizes these regions, the choice of likelihood reconstruction has substantial
impact on the interpretation of each event and the whole population.

We test this sensitivity with two formation scenarios.  Motivated by hierarchical growth scenarios and the pronounced peak near
\(\SampleStressNatalMassMean\,M_\odot\) in the black hole mass distributions inferred from GW observations~\cite{LIGO-O4a-cbc-population,LIGO-O4b-CBC-pop}
and \emph{Gaia} astrometry~\cite{vijaykumar2026seenheardintrinsicpopulations}, Section~\ref{sec:paper2_sample_stress} uses a narrow, slowly
spinning natal population and follows the mass and spin of a merger remnant when it pairs again with a natal black
hole. Section~\ref{sec:outliers_population} uses an illustrative isolated-binary population that favors similar
component masses and low effective spin. In each case we compare reweighting the released PE draws with integration of
continuous likelihood fits. %

\subsection{Testing events against hierarchical merger populations}
\label{sec:paper2_sample_stress}

Two particularly striking members of the GW census, GW241011 and GW241110~\cite{LIGO-O4-GW241011}, have rapidly spinning primaries of quite modest mass and large, oppositely signed values of \(\chi_{\rm eff}\).
The LVK identified GW241110 as a candidate hierarchical merger based on its unequal masses and rapidly spinning primary, and reconstructed possible first-generation ancestors under that hypothesis~\cite{LIGO-O4-GW241011}.
At the primary masses of these two binaries, however, the globular cluster models of \citet{gwastro-pop-OShaughnessySyntheticUniverses} predict a much narrower distribution of \(\chi_{\rm eff}\) than observed (see their Fig.~6 and Appendix~F).
As emphasized in Sec.~V\,A of Ref.~\cite{oshaughnessy2026hierarchicalfunctional}, mergers between black holes drawn from the low-mass peak of the GW census naturally produce remnants with the masses and spin magnitudes inferred for these two primaries.

In a dense stellar system, a merger remnant which remains bound after gravitational recoil can acquire another companion and merge again~\cite{gwastro-PopulationReconstruct-Hierarchical-WysockiDoctor2019,gwastro-pop-OShaughnessySyntheticUniverses}.
For comparable-mass, slowly spinning progenitors, the orbital angular momentum of the binary largely determines the remnant spin~\cite{gwastro-mergers-hierarchical-smallerBHs-Fishbach2017,BarausseRezzolla2009}.
If the spin of the remnant is isotropically distributed relative to the new orbital angular momentum, a narrow distribution of primary spin magnitudes can give rise to a broad, symmetric distribution of \(\chi_{\rm eff}\).

For concreteness, we specialize the coagulation model of \citet{oshaughnessy2026hierarchicalfunctional} (their Eq.~12) to the illustrative limit in which both progenitors and the remnant's subsequent companion are drawn from the same narrow natal mass peak.
Since the remnant has nearly twice the mass of either progenitor, this ansatz tightly constrains both the mass ratio (\(q\simeq 1/2\)) and the primary spin magnitude.
Writing \(y=(m,a,\hat{\boldsymbol s})\) for the mass, spin magnitude, and spin direction of a black hole, the natal density is
\begin{equation}
 \begin{split}
 p_1(y)={}&\frac{1}{4\pi}\,
 \mathcal N_{m>0}(m;\SampleStressNatalMassMean\,M_\odot,(\SampleStressNatalMassWidth\,M_\odot)^2)\\
 &{}\times\mathcal N_{0\leq a\leq 1}(a;\SampleStressNatalSpinMean,\SampleStressNatalSpinWidth^2).
 \end{split}
 \label{eq:hierarchy_natal_density}
\end{equation}
The subscripts denote normalized truncated Gaussians, and the spin direction is isotropic.

Let \(K(y,y')\) be the pairing kernel and \(T(y_{\rm r}\mid y,y')\) the remnant transfer density conditional on the merging pair. The first-generation encounters produce the bilinear gain term
\begin{equation}
 p_2(y_{\rm r})\propto\frac{1}{2}
 \int T(y_{\rm r}\mid y,y')\,K(y,y')\,p_1(y)p_1(y')\,dy\,dy' .
 \label{eq:hierarchy_remnant_transfer}
\end{equation}
For the deterministic remnant prescriptions used here, \(T\) is a delta distribution at the remnant predicted by the general-relativistic fits.
We use the forward model's radiated-energy polynomial in symmetric mass ratio and aligned spin for the remnant mass, and the Barausse--Rezzolla vector prescription~\cite{BarausseRezzolla2009} for the remnant spin.

We take the pairing kernel to be constant for both encounters and condition on remnant retention.
We compare the initial natal pairs with the population formed when their remnants pair with a fresh natal draw. The two pair densities, before ordering the components by mass, are
\begin{align}
 p_{11}(y,y') &\propto K(y,y')p_1(y)p_1(y'),\\
 p_{21}(y_{\rm r},y') &\propto K(y_{\rm r},y')p_2(y_{\rm r})p_1(y').
 \label{eq:hierarchy_pair_densities}
\end{align}
The remnant--natal medians in \((m_1,m_2,a_1)\) are \((\SampleStressMassOne\,M_\odot,\SampleStressMassTwo\,M_\odot,\SampleStressSpinOne)\), and the natal--natal median primary spin is \(\SampleStressNatalSpin\).

\begin{figure*}[!t]
\centering
\includegraphics[width=.82\textwidth]{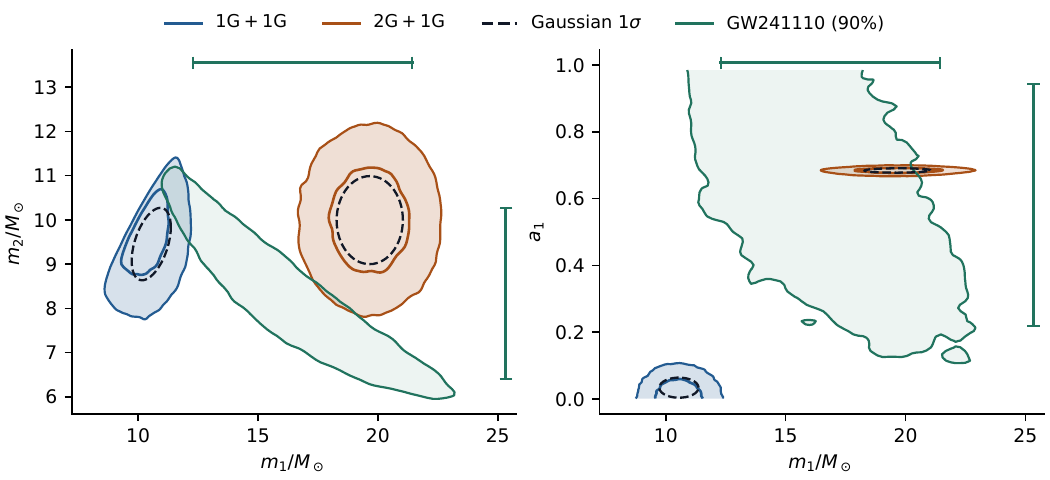}
\caption{Successive mergers drawn from the lower natal mass peak of \citet{oshaughnessy2026hierarchicalfunctional}.
Blue denotes natal pairs and orange a merger remnant paired with a natal black hole.
Contours enclose 50\% and 90\% of each population. Green shows the 90\% contour and 5th to 95th percentiles of the GW241110 \texttt{IMRPhenomXPHM-SpinTaylor} posterior~\cite{Colleoni2025SpinTaylor,LVK:GWTC5PE1}.
Dashed ellipses show the Gaussian approximations at one standard deviation, defined by half the central 68\% marginal interval. \llmfig}
\label{fig:paper2_hierarchy_population}
\end{figure*}

\begin{figure*}[!t]
\centering
\includegraphics[width=.875\textwidth]{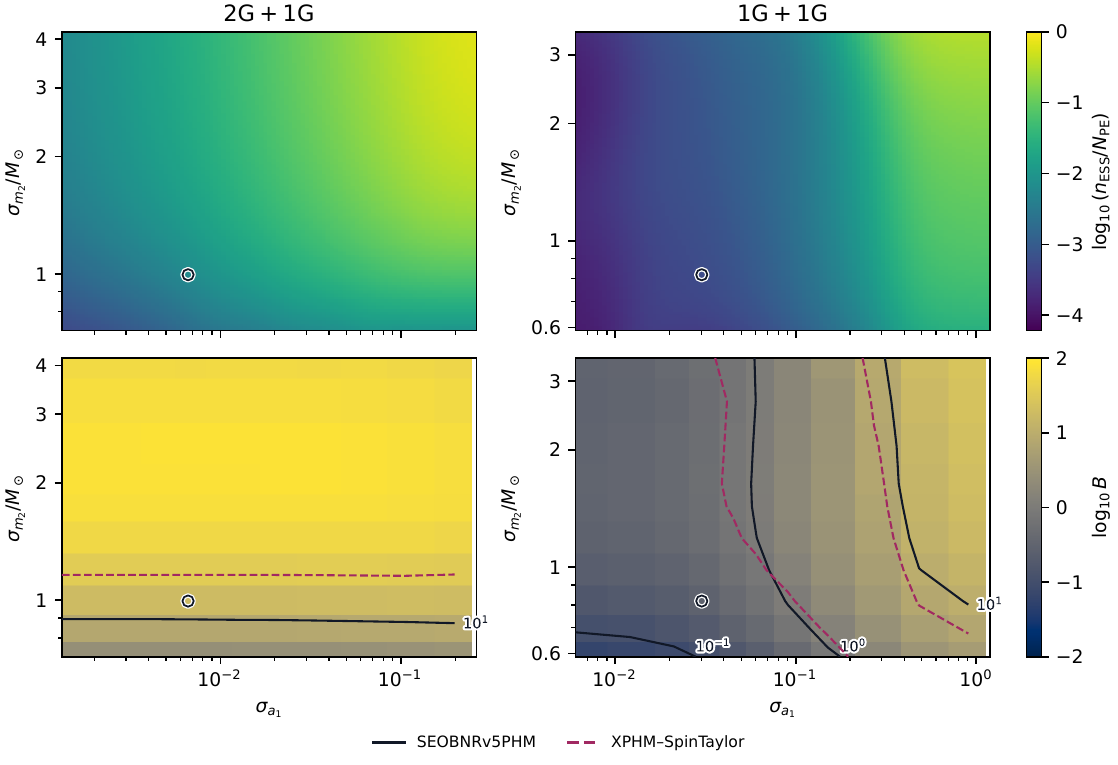}
\caption{GW241110 under the remnant--natal (left) and natal--natal (right) models of Fig.~\ref{fig:paper2_hierarchy_population}.
Circles mark the nominal mass and spin widths.
Top panels show the effective fraction of SpinTaylor samples after reweighting.
Bottom panels show the evidence relative to the original PE evidence for each waveform.
Color and solid contours give the SEOBNRv5PHM result and dashed contours the mean over SpinTaylor fits.
Both color scales are logarithmic. \llmfig}
\label{fig:paper2_sample_stress}
\end{figure*}

Cluster population fits can assign GW241110 to the cluster channel even when its event posterior has little overlap with the cluster predictions~\cite{gwastro-pop-OShaughnessySyntheticUniverses}.
For the natal population adopted here, very few released PE samples for GW241110 simultaneously reproduce the predicted component masses and primary spin magnitude, as Figs.~\ref{fig:paper2_hierarchy_population} and~\ref{fig:paper2_sample_stress} illustrate.
We therefore ask how much single-event likelihood each of the two narrow population predictions receives.
For an event with data \(d\), likelihood \(\mathcal L_w(d\mid\theta)\), and population density \(\pi_G(\theta)\) under waveform \(w\), the population-weighted event integral is
\begin{equation}
 Z_{w,G}=\int \mathcal L_w(d\mid\theta)\,\pi_G(\theta)\,d\theta .
 \label{eq:hierarchy_single_event}
\end{equation}
For each channel we approximate the forward distribution in \(x=(m_1,m_2,a_1)\) with a Gaussian centered on the marginal medians. Its standard deviations are half the central marginal interval widths, and its correlation matrix comes from the forward draws.
For each waveform we normalize \(G_w\) over the values of \(x\) allowed by the PE prior.
At fixed \(x\) we retain the PE prior for the remaining parameters.
With the marginal PE posterior \(p_w(x\mid d)\) and prior \(\pi_w(x)\), Eq.~\eqref{eq:hierarchy_single_event} gives
\begin{equation}
 B_w(G)=\frac{Z_{w,G}}{Z_{w,\mathrm{PE}}}
       =\int G_w(x)\,\frac{p_w(x\mid d)}{\pi_w(x)}\,dx .
\end{equation}
We evaluate this ratio by directly reweighting the released SpinTaylor samples, integrating three seven-coordinate SpinTaylor posterior fits, and integrating the nine-dimensional SEOBNRv5PHM likelihood fit.

Figure~\ref{fig:paper2_hierarchy_population} shows why the two channels stress different parts of the likelihood.
The remnant--natal target overlaps the posterior in primary mass and spin but lies off its ridge in the two-mass plane.
The natal--natal target lies near the low-mass end of that ridge and is separated from the posterior in primary mass and spin.
In Fig.~\ref{fig:paper2_sample_stress} we widen the two mass scales together and vary the spin scale separately.
For a specified effective sample size, the number of PE samples required for direct reweighting scales inversely with the effective fraction \(n_{\rm ESS}/N_{\rm PE}\) shown in the upper panels.
For sufficiently narrow mass and spin distributions this number can become prohibitive, particularly for the natal--natal population.
With a continuous likelihood fit we can concentrate the integration on the masses and spins predicted by each population.
We can thus evaluate \(B_w(G)\) for both populations over the full range of widths shown in the lower panels.

\subsection{Testing events against isolated binary populations: targeted likelihood evaluations improve the fit for GW241011}
\label{sec:outliers_population}

For some events, additional targeted evaluations can substantially improve the likelihood fit.
To demonstrate this, we consider a model of isolated binary evolution motivated by the limiting case of negligible natal black hole spins.
Isolated binary evolution is expected to contribute appreciably to the GW census~\cite{Zevin_2017,MANDEL20221,gwastro-pop-OShaughnessySyntheticUniverses}.
We give the specific assumptions of our synthetic field-binary model in Appendix~\ref{app:field_prior}.
In brief, it favors comparable masses and small, preferentially positive $\chi_{\rm eff}$.
GW241011 and GW241110 are in strong tension with this prior.
In this regime a few PE samples can dominate the estimate of the population likelihood~\cite{qazalbash2026narrowpopulationinferenceenhanced}, necessitating direct likelihood evaluations in the tails of the PE posteriors.

\begin{figure*}[t]
 \centering
 \includegraphics[width=.95\textwidth]{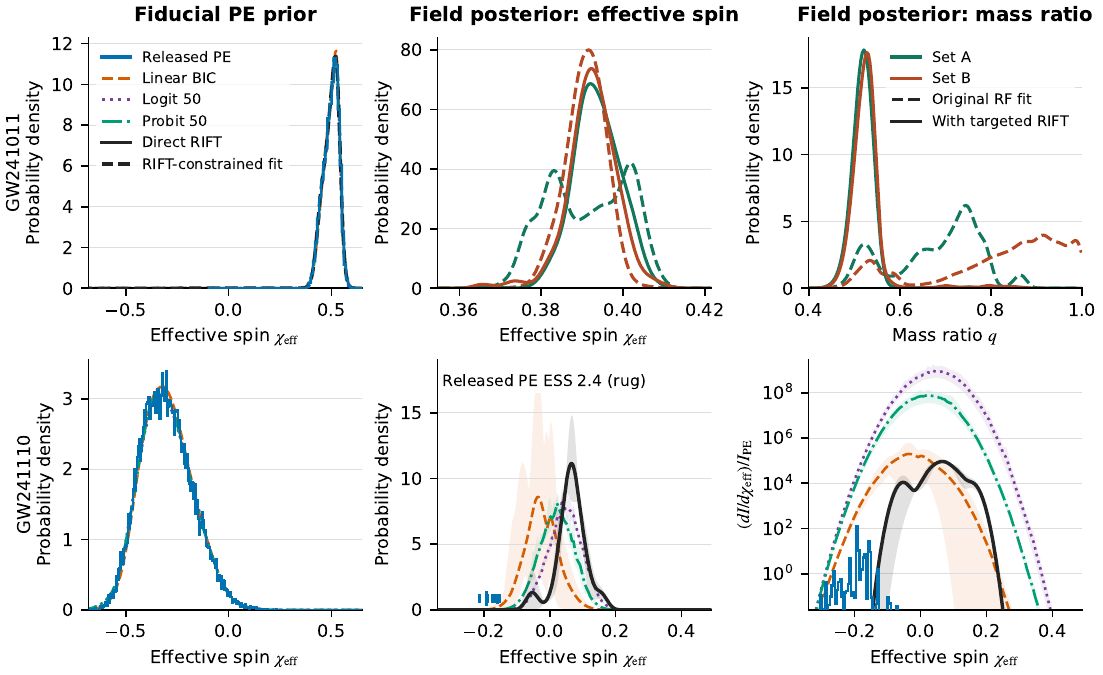}
 \caption{\label{fig:gmm_gw241011_field}\textbf{Effect of an isolated-binary population prior on GW241011 and GW241110.}
 \emph{Left.} Effective-spin posteriors under the original PE prior. The dashed black curve for GW241011 uses a fit constrained by direct RIFT evaluations.
 \emph{Upper center and right.} Effective spin and mass ratio for GW241011 under the field prior.
 For each set of likelihood evaluations (A and B), dashed curves show the original random-forest fit and solid curves show the fit after the additional evaluations described in Fig.~\ref{fig:gw241011_cip_refinement}.
 \emph{Lower center and right.} For GW241110 we show the effective-spin posterior under the field prior and the contribution per unit $\chi_{\rm eff}$ to the field evidence, divided by the total field evidence estimated from the released samples.
 Linear BIC uses linear coordinates and selects the component count by the Bayesian information criterion.
 Logit 50 and Probit 50 use the respective coordinate transforms with fifty components each.
 Ticks mark the bins with the largest contributions from those samples.
 Colored bands span repeated fits and integrations. Black curves show direct RIFT results, with gray bands spanning independent integrations.
 We use the SEOBNRv5PHM samples for GW241011 and the IMRPhenomXPHM-SpinTaylor samples for GW241110 from the GWTC-5.0 parameter estimation release (Part 1, v2)~\cite{LVK:GWTC5PE1}. \llmfig}
\end{figure*}

\begin{figure*}[t]
 \centering
 \includegraphics[width=.74\textwidth]{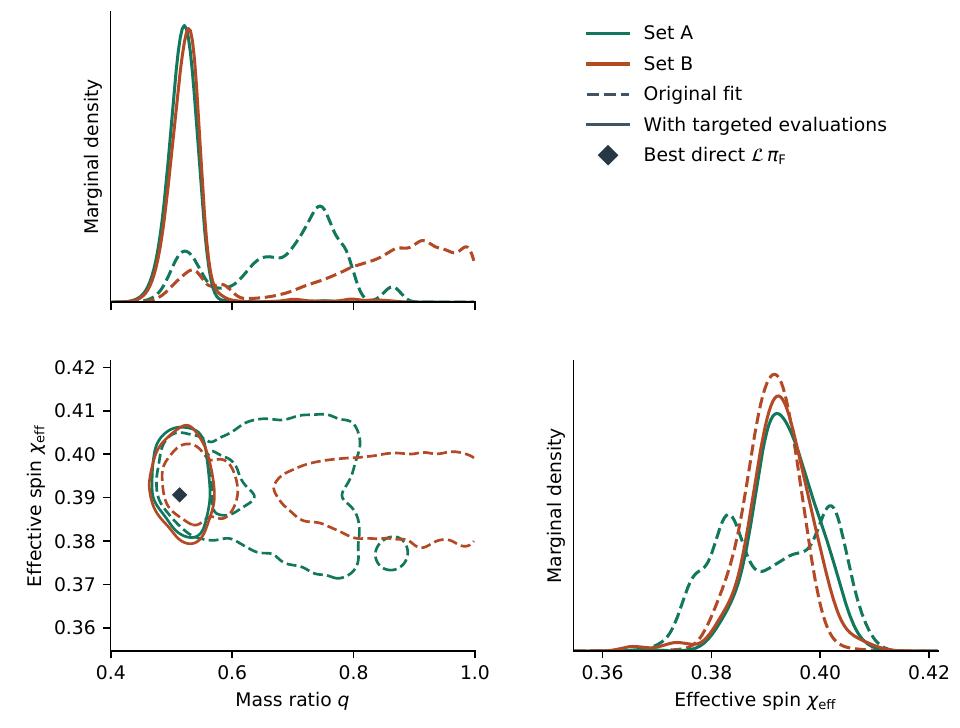}
 \caption{\label{fig:gw241011_cip_refinement}\textbf{Mass ratio and effective spin of GW241011 under the isolated-binary prior.}
 The original fits (dashed) differ most for nearly equal masses.
 Green and orange denote two sets of RIFT likelihood evaluations (A and B).
 We added evaluations where the fits predicted high posterior density but few likelihood values were available.
 The revised fits (solid) agree on the location of the dominant mass-ratio peak, with little change in the peak of $\chi_{\rm eff}$.
 Each curve combines repeated integrations starting from the same sampling distribution.
 Contours enclose the 90\% highest posterior density region.
 The diamond marks the evaluated point with the largest product of likelihood and prior density, $\mathcal L\,\pi_{\rm F}$. \llmfig}
\end{figure*}

For GW241011 we fit the nine-dimensional RIFT likelihood with random forests.
Additional targeted evaluations bring the two initially discrepant fits into agreement on the mass ratio inferred under a field prior (Figs.~\ref{fig:gmm_gw241011_field} and~\ref{fig:gw241011_cip_refinement}).
For GW241110 we compare seven-dimensional Gaussian mixture fits to the PE posterior with direct RIFT integrations.
The targeted GW241011 evaluations reuse the H1 and V1 BayesWave PSDs from the 4096~Hz production RIFT inputs for a 32~s segment. These PSDs are available in the public GWTC-5.0 SEOBNRv5PHM data~\cite{LVK:GWTC5PE1}.
The GW241110 integrations use the public LVK parameter-estimation PSDs~\cite{LVK:GWTC5PE1}.
Both sets of direct evaluations use nominal calibration.
The fits reproduce the bulk of both PE posteriors in $\chi_{\rm eff}$ (Fig.~\ref{fig:gmm_gw241011_field}, left).
The field prior emphasizes opposite tails of these distributions, toward smaller $\chi_{\rm eff}$ for GW241011 and larger $\chi_{\rm eff}$ for GW241110.

\paragraph*{GW241011.}
Under the field prior, random-forest fits to two sets of RIFT likelihood evaluations both favor more nearly equal masses than the original PE analysis, but disagree on the magnitude of the shift (dashed curves in Fig.~\ref{fig:gw241011_cip_refinement}).
We targeted regions where the fits predicted high posterior density under the field prior despite few nearby likelihood evaluations.
Direct RIFT evaluations there often gave substantially lower likelihoods than predicted. Independent integrations confirmed these values.

We refit the likelihood including the new evaluations and repeated the integrations from the same initial sampling distribution.
The broad maxima at large $q$ disappear. Both fits now peak near the point with the largest evaluated $\mathcal L\,\pi_F$ (diamond in Fig.~\ref{fig:gw241011_cip_refinement}).
Refinement reduces the inferred shift toward equal masses while scarcely changing the peak in $\chi_{\rm eff}$.

\paragraph*{GW241110.}
The original PE posterior peaks at negative $\chi_{\rm eff}$, whereas direct RIFT integrations place most of the field posterior at $\chi_{\rm eff}>0$ (Fig.~\ref{fig:gmm_gw241011_field}, bottom).
The linear mixture assigns less probability to positive effective spin. The logit and probit mixtures give much larger field integrals than RIFT.
Neither the released samples nor the direct integrations yield enough effective samples to estimate the field evidence precisely.

\subsection{The importance of accurate fits including outliers}\label{sec:population}
Two likelihood fits can reproduce the bulk of a single-event posterior under the original prior yet lead to different population inferences.
A population model can assign substantial weight to regions that contain little posterior probability, so even a small difference in a tail can change an event's contribution to the population likelihood.
Such differences can shift the inferred mass-ratio or redshift distribution if they recur systematically across events or affect a single, particularly informative outlier.

\begin{figure*}[!t]
 \centering
 \includegraphics[width=\textwidth]{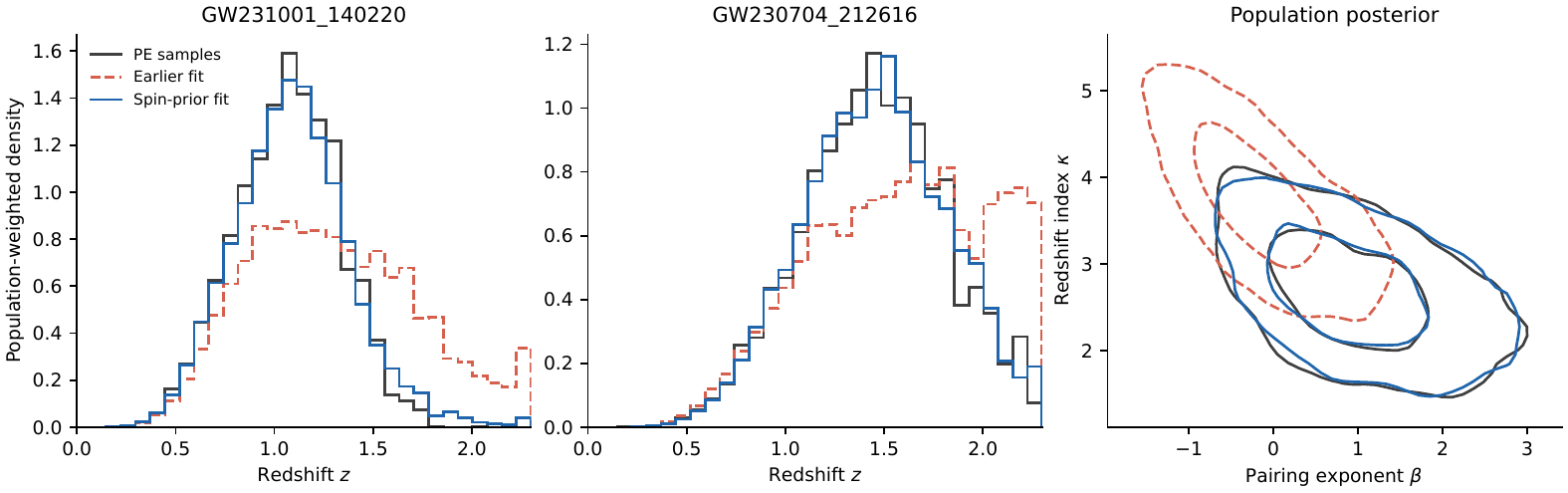}
 \caption{\label{fig:population_reweight_tails}\textbf{Effect of the likelihood fit on redshift and population inference.} \emph{Left and center.}
 For GW231001\_140220 and GW230704\_212616, we reweight the public PE samples (black), fits using the earlier method (red) and fits incorporating the conditional effective-spin prior (blue) using the same draws from the GWTC-4 population posterior~\cite{LIGO-O4a-cbc-population,GWTC4PopulationData}.
 We scale each redshift density to unit integral before averaging over draws.
 The omitted spin components retain their original conditional prior.
 \emph{Right.} Contours enclose 50\% and 90\% of the joint posterior for the pairing exponent $\beta$ and redshift index $\kappa$.
 We apply each method to every event in the catalog, using the same colors as in the two examples. \llmfig}
\end{figure*}

Figure~\ref{fig:population_reweight_tails} illustrates this effect for two distant events.
In both examples the earlier fits assign more probability to high redshift than the reweighted GWTC-4.1 PE samples for GW231001\_140220 and GW230704\_212616~\cite{LIGO-O4a-cbc-catalog_results,LIGO-O4a-cbc-catalog_methods,GWTC41PE}.
The fits incorporating the conditional effective-spin prior reproduce the reweighted distributions more closely.
Applied to the full catalog, the earlier fits favor a smaller pairing exponent $\beta$ and a larger redshift index $\kappa$ than the PE samples. The fits incorporating the spin prior give a joint posterior close to that inferred from PE.
The Release Supplement describes the fits and the catalog comparison.

Agreement with reweighted PE leaves open whether the available samples
resolve the likelihood tail. Direct RIFT evaluations probe that region
for GW230820\_212515~\cite{LIGO-O4a-cbc-catalog_results} and GW190929\_012149~\cite{LIGO-O3-O3a_final-catalog}.
These evaluations use the public PE PSDs and nominal calibration.
For GW190929\_012149 the fit follows the deficit in
its training samples, while other public analyses give different
distance tails. The Release Supplement gives the
direct comparisons and their effect on the event integrals.

\section{Conclusions}
\label{sec:conclude}
In this work, we describe a novel technique to reconstruct, validate, and extend an approximate (marginal)
likelihood which characterizes the consistency of a gravitational wave event with candidate intrinsic parameters and
distance.   Our approach can be initialized from any pre-existing analysis.  This approach to characterizing
gravitational wave sources enables scientific investigations into the gravitational wave population that are inaccessible
to analysis frameworks relying either (a) on posterior samples alone to characterize each event, or
(b) on a likelihood derived only from those samples.  In the first case, as other studies have long demonstrated
\cite{2022arxiv220400461e,2023MNRAS.526.3495T,gwastro-pop-HussainLivingEdgeTesting2025},  the supply of posterior samples can quickly be exhausted, preventing tests of populations in
tension with any individual observation.   In the second case,  as we demonstrate in this work, an analysis derived only
from posterior samples can require extreme extrapolation away from a fiducial posterior, in a regime where uninformed
extrapolation breaks down.  By contrast, our algorithm provides a method to assess and revise the likelihood model, no
matter how challenging the question.  In brief,
the distinctive contribution of this work is the ability to identify when an astrophysical question
exhausts the information in released posterior samples, return to the strain data, and improve the
answer with targeted likelihood evaluations.

We do not compute population evidences in this work. Targeted likelihood
evaluations are even more important for estimating population evidences
than for inferring population parameters. Factors independent of the
population parameters cancel in the normalized posterior but enter the
evidence. Narrow features in a population model or tension between the
model and an individual event can leave only a few posterior samples
contributing appreciably to an event integral. Since the population
likelihood contains the product of these integrals, the resulting loss
of precision in the population evidence can be catastrophic.

While our approach can be initialized from any pre-existing analysis, due to many technical subtleties in parameter
estimation that can produce small but systematic differences between different data handling choices, we anticipate it
will be most efficient to perform this analysis starting with and remaining within the RIFT source parameter inference
package, to maximize consistency in all stages of an analysis.

\begin{acknowledgments}
ROS acknowledges support from NSF grants \mbox{PHY-2012057}, \mbox{PHY-2309172}, and \mbox{PHY-2206321}.
The authors are grateful for computational resources provided by the LIGO Laboratory and
supported by National Science Foundation Grants \mbox{PHY-0757058} and \mbox{PHY-0823459}. This research has
made use of data or software obtained from the Gravitational Wave Open Science Center
(gwosc.org), a service of the LIGO Scientific Collaboration, the Virgo Collaboration, and KAGRA.
The O4a and O4b open-data releases are described in Refs.~\cite{LIGO-O4a-opendata,LIGO-O4b-opendata}. This material is based
upon work supported by NSF's LIGO Laboratory which is a major facility fully funded by the
National Science Foundation, as well as the Science and Technology Facilities Council (STFC) of
the United Kingdom, the Max-Planck-Society (MPS), and the State of Niedersachsen/Germany for
support of the construction of Advanced LIGO and construction and operation of the GEO600
detector. Additional support for Advanced LIGO was provided by the Australian Research Council.
Virgo is funded, through the European Gravitational Observatory (EGO), by the French Centre
National de Recherche Scientifique (CNRS), the Italian Istituto Nazionale di Fisica Nucleare
(INFN) and the Dutch Nikhef, with contributions by institutions from Belgium, Germany, Greece,
Hungary, Ireland, Japan, Monaco, Poland, Portugal, Spain. KAGRA is supported by Ministry of
Education, Culture, Sports, Science and Technology (MEXT), Japan Society for the Promotion of
Science (JSPS) in Japan; National Research Foundation (NRF) and Ministry of Science and ICT
(MSIT) in Korea; Academia Sinica (AS) and National Science and Technology Council (NSTC) in
Taiwan.

This research used services provided by the OSG Consortium~\cite{Pordes_2007,Sfiligoi_2009,OSG-OSPool,OSG-OSDF},
supported by National Science Foundation awards 2030508 and 2323298.
\end{acknowledgments}

\FloatBarrier
\appendix

\section{Use of large language models}
\label{app:llm}

We used large language model (LLM) agents throughout this work, following the
APS policy on the appropriate use of AI tools. We directed these agents in
a role qualitatively equivalent to that of research staff. They carried out
assigned calculations, returned preliminary reports and findings, and
drafted initial proposals for material to incorporate into the text,
including first drafts of many sections. LLM
agents operated the analysis and plotting tools that produced every figure
in this paper, and generated those figures with those tools. The authors
revised all drafted text and decided what entered the paper. All
calculations were carried out under exhaustive human direction. Both the
calculations and the code developments behind them were subjected to
adversarial review and to repeated cross-validation tests. The workflow,
its documentation conventions, and its review procedures are described in
Ref.~\cite{whitepaper-transparent-agentic-science}. The authors take full
responsibility for the content of this paper.

\begingroup
\makeatletter
\renewenvironment{table*}[1][]{%
  \par\onecolumngrid
  \vspace{6pt}%
  \noindent\begin{minipage}{\linewidth}%
  \def\@captype{table}%
  \section{Catalog recovery statistics}%
  \label{app:native_recovery_scores}%
  Table~\ref{tab:posterior_native_cdf} summarizes the native-prior marginal recovery scores.\par\medskip
}{\end{minipage}\par\clearpage\twocolumngrid}
\makeatother
\begin{table*}[t]
\centering
\caption{\label{tab:posterior_native_cdf}\textbf{Marginal recovery for the fits in Fig.~\ref{fig:posterior_fit_js_cdf}.} Entries give held-out JS divergences in bits for recovery of the native PE posteriors. The GWTC-5.0 full-spin scores include low-mass waveform replacements. Quantiles and exceedance fractions use the scored events. The review column counts events above $0.008$ bits in 4D and $0.004$ in 9D. The cohorts have different event selections.}
\begin{tabular}{lrrrrrr}\hline
Marginal & Scored/eligible & Median & 90th pct. & Maximum & $>0.015$ bits (\%) & Above review cut \\ \hline
\multicolumn{7}{l}{\textit{4D long-EM and component refits}} \\
$\mathcal{M}_{c,\mathrm{src}}/M_\odot$ & 203/204 & 0.0043 & 0.0060 & 0.0079 & 0.0 & 0 \\
$q$ & 203/204 & 0.0039 & 0.0056 & 0.0069 & 0.0 & 0 \\
$\chi_{\mathrm{eff}}$ & 203/204 & 0.0041 & 0.0054 & 0.0083 & 0.0 & 1 \\
$z$ & 203/204 & 0.0044 & 0.0059 & 0.0073 & 0.0 & 0 \\
\hline
\multicolumn{7}{l}{\textit{9D full spin (GWTC-5.0 and GWTC-6.0)}} \\
$\mathcal{M}_{c,\mathrm{src}}/M_\odot$ & 335/335 & 0.0012 & 0.0022 & 0.0060 & 0.0 & 3 \\
$\eta$ & 335/335 & 0.0014 & 0.0026 & 0.0044 & 0.0 & 4 \\
$\chi_{\mathrm{eff}}$ & 335/335 & 0.0013 & 0.0022 & 0.0052 & 0.0 & 2 \\
$z$ & 335/335 & 0.0012 & 0.0022 & 0.0050 & 0.0 & 4 \\
$\chi_p$ & 335/335 & 0.0008 & 0.0015 & 0.0031 & 0.0 & 0 \\
\hline
\end{tabular}
\end{table*}

\endgroup

\section{Isolated-binary population prior}
\label{app:field_prior}

Let $m_1$ and $m_2$ be the source-frame component masses, with $m_1\geq m_2$.
We use $x=(m_1,q,z,\chi_{\rm eff})$, where $q=m_2/m_1$ and
$\chi_{\rm eff}=(\chi_{1z}+q\chi_{2z})/(1+q)$.
We use an illustrative prior based on the phenomenological field component
of Ref.~\cite[Sec.~II.5]{gwastro-pop-OShaughnessySyntheticUniverses}. Its primary-mass
factor $G_m(m_1)$ is Gaussian with mean $11\,M_\odot$ and width
$1\,M_\odot$. It applies a $q^3$ pairing factor and uses a Gaussian in
$\chi_{\rm eff}$ centered at \gmmFieldMean{} with width \gmmFieldWidth{}.
We require $5\,M_\odot\leq m_1\leq45\,M_\odot$,
$m_2\geq3\,M_\odot$, and $z\leq1.5$, in addition to the restrictions of the original event analysis. Component spin magnitudes and tilts can still vary at fixed
$\chi_{\rm eff}$.

For both events the fiducial prior is uniform in detector-frame component
masses and uniform in comoving volume per unit source time. In $x$,
$\pi_0(x)\propto m_1(1+z)(dV_c/dz)\,\pi_0(\chi_{\rm eff}\mid q)$,
where $\pi_0(\chi_{\rm eff}\mid q)$ is induced by the fiducial spin prior.
The resulting field weight is
\begin{equation}
 w_F(x)=\frac{\pi_F(x)}{\pi_0(x)}
 \propto \frac{G_m(m_1)q^3(1+z)^{0.7}}{m_1/M_\odot}
          \frac{G_F(\chi_{\rm eff})}{\pi_0(\chi_{\rm eff}\mid q)} ,
 \label{eq:outliers_field_weight}
\end{equation}
where $G_F$ is the field spin Gaussian restricted to the allowed spin
range. The comoving-volume factor cancels in the ratio, and the factor
$(1+z)^{0.7}$ tilts the field weight toward larger redshifts.
For the remaining variables $h$, including the spin degrees of freedom
at fixed $\chi_{\rm eff}$, we carry the fiducial conditional prior into the field
model, $\pi_F(x,h)=\pi_F(x)\pi_0(h\mid x)$. For a likelihood method $k$,
this gives the same projected likelihood
\begin{equation}
 \overline{\mathcal L}_k(x)
 = \int dh\,\mathcal L_k(x,h)\pi_0(h\mid x)
 \label{eq:outliers_field_projection}
\end{equation}
under either prior. Thus this test changes the effective-spin distribution
and leaves the prior on the remaining spin parameters unchanged at fixed $x$.

Let $p_{0,k}(x\mid d)$ be the normalized fiducial posterior obtained
from $\overline{\mathcal L}_k\pi_0$. Define
\begin{equation}
 H_k(\chi_{\rm eff})=\int dm_1\,dq\,dz\;p_{0,k}(x\mid d)\,w_F(x).
 \label{eq:outliers_field_integral}
\end{equation}
For the mixtures we integrate over the spin magnitudes and tilts
to form $p_{0,k}(x\mid d)$, using the conditional tilt distribution to
integrate the probability in each effective-spin bin.
For released samples, the corresponding bin contribution is the sum of
$w_F$ over that bin divided by the total number of samples.

For GW241110 we divide $H_k$ in the lower-right panel of Fig.~\ref{fig:gmm_gw241011_field} by the integral of $H$ estimated from the released PE samples. This common normalization is independent of the population parameters and cancels in the population posterior.

\input{paper2_distance_export.bbl}
\end{document}


\title{Release Supplement for Likelihood reconstruction with RIFT}
\author{R. O'Shaughnessy}
\affiliation{\RIT}
\author{Y. Hemrattaphan}
\affiliation{Rochester Institute of Technology, Rochester, New York 14623, USA}
\author{J. Lange}
\affiliation{Cardiff University}
\author{A. Jan}
\affiliation{California Institute of Technology}
\author{M. Qazalbash}
\affiliation{\RIT}
\author{M. Zeeshan}
\affiliation{\RIT}
\maketitle

We specify the priors, redshift distributions and fitting objectives for the posterior-derived likelihoods in the main paper.
The validation and release section documents the public fit collections, their held-out checks, and the tests of distance tails.

\section{Priors and bounded mixtures for posterior-derived likelihoods}
\label{ap:posterior_fits}

\subsection{Distance-marginalized masses and aligned spin}\label{ap:posterior_fit_three}

For parameters of interest $x$ and nuisance parameters $y$, the sample reconstruction preserves the marginalized likelihood defined in the main paper,
\begin{equation}
 \widetilde{\cal L}(x)=\int {\cal L}(D\mid x,y)p_0(y\mid x)\,dy.
 \label{eq:posterior_fit_target}
\end{equation}
The original PE analysis fixes $p_0(y\mid x)$.
To change the redshift distribution, we reweight the joint samples before integrating over redshift.
Let $s=(\mathcal{M}_{c,\mathrm{src}},\eta,\chi_{\mathrm{eff}})$ and let $\psi$ denote the remaining nuisance variables.
For a redshift density $\rho(z)$, a source-frame target has the form
\begin{equation}
 \begin{split}
 {\cal L}_{\rho}(s)=\int &{\cal L}(D\mid s,z,\psi)\rho(z)p_0(\psi\mid s,z)\\
 &{}\times I_{S_0}(s,z,\psi)\,dz\,d\psi,
 \end{split}
 \label{eq:posterior_fit_redshift}
\end{equation}
where $I_{S_0}$ restricts the integral to parameters allowed by the original PE analysis.
Any assumed independence of the nuisance conditional from redshift is part of this target definition.
We normalize $\rho(z)$ over the full redshift interval, even when the PE mass limits exclude some redshifts at a given source mass.
For the reference distributions we use $\rho(z)\propto(dV_c/dz)/(1+z)$, where $V_c$ is comoving volume.
Their coordinate cosmology is flat $\Lambda$CDM with $H_0=67.9\,\mathrm{km\,s^{-1}\,Mpc^{-1}}$, $\Omega_m=0.3065$, and $T_{\mathrm{CMB}}=0$.

A uniform prior on detector-frame component masses gives a prior density in detector-frame chirp mass and symmetric mass ratio proportional to
\begin{equation}
 J(\mathcal{M}_c,\eta)=\mathcal{M}_c\,\frac{\eta^{-6/5}}{\sqrt{1-4\eta}}.
 \label{eq:posterior_fit_mass_measure}
\end{equation}
The induced effective-spin prior is conditional on $q=m_2/m_1\leq1$, with $\eta=q/(1+q)^2$.
It follows from the original component-spin distributions, including their magnitude and tilt bounds.
A pooled effective-spin density generally does not supply this conditional prior.

Transforming both detector masses to source masses introduces a density Jacobian $(1+z)^2$.
To remove this factor and replace the PE redshift density with $\rho(z)$, we weight the samples by
\begin{equation}
 w_{\rm fwd}\propto\frac{\rho(z)}{p_{0,z}(z)}(1+z)^{-2}.
 \label{eq:posterior_fit_forward_weights}
\end{equation}
Here $p_{0,z}$ is the PE prior density in redshift, including the distance-to-redshift Jacobian when needed.
Under the documented mass and spin assumptions, the projected reference is proportional to
$ {\cal L}_{\rho}(s)J(\mathcal{M}_{c,\mathrm{src}},\eta)p_0(\chi_{\mathrm{eff}}\mid q)$.
Dividing by the mass and effective-spin prior factors gives a flat-coordinate likelihood reference when its weighted information is sufficient.
The scalar likelihood itself acquires no density Jacobian when its arguments are transformed.

The recovery comparisons use a uniform prior over
$\mathcal{M}_{c,\mathrm{src}}\in[0.1,500]\,M_\odot$, $\eta\in(0,1/4]$, and $\chi_{\mathrm{eff}}\in[-1,1]$, subject to the limits of the original PE analysis.
The spin-Gaussian view multiplies this prior by $\exp[-\chi_{\mathrm{eff}}^2/(2\sigma_\chi^2)]$, with $\sigma_\chi=0.2$.
Both comparisons retain the redshift density $\rho(z)$ in ${\cal L}_{\rho}$.
Their prior densities are normalized over the allowed region for posterior recovery.

\subsubsection{Bounded quadratic components and fitting objectives}

A bounded conditional component can be written
\begin{equation}
 g_k(s)=\frac{e^{a_k\eta+b_k\eta^2}}{A_k}
 {\cal N}_2\!\left((\mathcal M_{c,\mathrm{src}},\chi_{\rm eff});c_k+B_k\eta,C_k\right).
 \label{eq:posterior_fit_component}
\end{equation}
We compute $A_k$ by integrating the bounded quadratic with respect to $\eta$ over its allowed range.
The vector $c_k$, slope $B_k$, and positive-definite covariance $C_k$ specify the conditional Gaussian.
An alternative normalizes a joint quadratic over bounded $(\eta,\chi_{\mathrm{eff}})$ and uses a conditional Gaussian chirp mass.
Both forms retain cross-coordinate terms.

The likelihood approximation is
\begin{equation}
 \widetilde{\cal L}_{\rm fit}(s)\propto I_{S_0}(s)\sum_{k=1}^{K}\omega_k g_k(s),
 \qquad \omega_k\geq0.
 \label{eq:posterior_fit_mixture}
\end{equation}
Additional physical and coupled mass cuts apply after mixing.
Any omitted boundary correction in the fitting normalizer requires a separate numerical bound-effect check.
Even for smooth components, the density can be discontinuous at the imposed limits.

After dividing the sample weights by the prior density, we fit the normalized joint density by maximum likelihood.
If inverse-prior weights carry insufficient information, one can instead fit a forward posterior with log shape $h_\theta(s)$.
For training samples $s_i$ with the normalized forward weights $w_i$ of Eq.~\eqref{eq:posterior_fit_forward_weights}, its objective is
\begin{equation}
 \Phi(\theta)=\log\int_{S_0}e^{h_\theta(s)}p_a(s)\,ds
 -\sum_i w_i h_\theta(s_i).
 \label{eq:posterior_fit_forward_objective}
\end{equation}
The prior term independent of $\theta$ has been omitted.
For quadratic features, the sample moments enter this objective as sufficient statistics; they are not Gaussian location and covariance parameters.

If $\alpha_k$ is a fitted posterior component fraction, its likelihood amplitude is proportional to $\alpha_k/Z_{k,a}$, where
$Z_{k,a}=\int_{S_0}e^{h_k(s)}p_a(s)\,ds$.
Using $\alpha_k$ directly as a likelihood mixture fraction would retain the fitting prior's component-volume effect.
We check these integrals with independent sets of samples and compute the effective sample size from the original weights.
Resampling adds no independent information.
The remaining event-wide multiplicative constant is undetermined, so these reconstructions supply shapes and within-event prior-integral ratios, without an absolute evidence measurement.

\subsection{Retaining distance with masses and aligned spin}
\label{sup:release_fit_four}

We fit the posterior in $x=(\mathcal M_{c,\mathrm{src}},\eta,\chi_{\rm eff},z)$.
A direct likelihood fit uses the joint posterior samples with the marginal PE prior density removed, rather than independent draws of the four marginal distributions.
For each sample we evaluate the effective-spin prior at that sample's mass ratio.
Transverse spins, spin difference and extrinsic variables retain their source conditional prior at fixed $x$.

For the posterior-fitting variant we use detector chirp mass, $\delta=\sqrt{1-4\eta}$, effective spin and log redshift.
Let $\pi_{0,e}(\chi_{\rm eff}\mid q)$ be the effective-spin density induced by the original uniform-magnitude, isotropic component-spin prior with the event's bounds.
We include this density as a factor in each component,
\begin{equation}
 \begin{aligned}
 \widehat p_e(x\mid d_e)&\propto \pi_{0,e}(\chi_{\rm eff}\mid q)\sum_k \alpha_k\,f_k(\tau)\\
 &\qquad{}\times\mathcal N_2(\zeta;c_k+B_k\tau,\Sigma_k), \\
 f_k(\tau)&=\frac{\exp(b_k^{\rm T}\tau+\tfrac12\tau^{\rm T}Q_k\tau)}{N_k},
 \end{aligned}
 \label{eq:posterior_fit_four_component}
\end{equation}
with $\tau=(\delta,\chi_{\rm eff})$ and $\zeta=(\mathcal M_{c,\mathrm{det}},\ln z)$, both standardized.
The constant $N_k$ integrates $\pi_{0,e}\exp(b_k^{\rm T}\tau+\tfrac12\tau^{\rm T}Q_k\tau)$ over the values of $\tau$ allowed by the PE prior.
We fit the posterior by expectation maximization using the original sample weights.
The common factor $\pi_{0,e}$ cancels from the component responsibilities.

Dividing the fitted posterior by the native prior cancels $\pi_{0,e}$ exactly.
The likelihood therefore depends on effective spin through the fitted quadratic exponents, and no density is divided by a vanishing prior near the spin limits.
All other chart factors and the event-specific distance density are removed explicitly.
We normalize the density subject to the original PE limits and any additional joint constraints.
Section~\ref{ap:archived_population_fits} describes the other fits and the priors used to construct them.

This independently fitted aligned-distance product differs from the four-dimensional \emph{projection} of a full-spin posterior used in some catalog recovery tests.
The projection integrates the fitted full-spin density over the omitted spin coordinates.
It does not define a second independent likelihood fit.
A new prior on those omitted spins cannot be imposed using the projection alone.

\subsection{Validation, release and tail tests of the four-dimensional fits}
\label{ap:posterior_fit_release}

Table~\ref{tab:posterior_fit_release} summarizes the four-dimensional fits in public release \fitReleaseVersion{}~\cite{gw-event-likelihood-fits-v1} (\fitRelDOI).
Release v1.2.0~\cite{gw-event-likelihood-fits-v1-2} retains those fits. Its companion archives provide distance-prior arrays and reconstruction checks for the original population roster~\cite{gw-event-likelihood-fits-companions-v1-2}.
The final waveform substitutions, the complete pair of fit sets for the catalog comparison, and the targeted GW241011 likelihood evaluations remain outside that release.
The extended EM collection uses both parts of the GWTC-5.0 PE release~\cite{LVK:GWTC5PE1,LVK:GWTC5PE2}.
The joint-reference collection includes GWTC-4.0 v1~\cite{GWTC4PEv1}, superseded by the likelihood correction in v2~\cite{GWTC4PEv2}.
The O4a catalog analysis uses GWTC-4.1~\cite{GWTC41PE}.

For the fits incorporating the conditional spin prior, we reserve one fifth of the samples for validation (seed 73 for the primary split).
When the PE samples identify the underlying intrinsic draw, we assign all samples from that draw to the same subset.
Otherwise we split the samples individually, so the training and test sets can share intrinsic parameters.
We compare the fit with the held-out samples under the PE prior and six population models.
For each model we compute the log ratio of its event integral to that of the first model in the release's \texttt{population\_targets} list.
We apply the following limits:
\begin{itemize}
\item marginal JS of $(\mathcal M_{c,\mathrm{src}},q,\chi_{\rm eff},z)$ at most \fitRelLimitMarginal{} bits, and one-dimensional KS distance at most \fitRelLimitKS{};
\item JS of each two-dimensional projection at most \fitRelLimitProjection{} bits;
\item JS of the mass-ratio distribution in each of three redshift bins ($q\mid z$) at most \fitRelLimitQz{} bits;
\item held-out reference effective sample size at least \fitRelLimitRefESS{}, and proposal effective sample size at least \fitRelLimitPropESS{};
\item absolute difference in each log ratio between the fit and the held-out PE samples of at most \fitRelLimitResponse{} nats, and between the two halves of the integration sample of at most \fitRelLimitHalf{} nats.
\end{itemize}

For the extended EM collection we allow up to 2000 iterations and require the four checks on posterior shape under the PE prior to pass on all three splits.
Table~\ref{tab:posterior_fit_release} includes the results under population reweighting.

\AddToHookNext{env/tabular/begin}{\setlength{\tabcolsep}{5pt}}
\begin{table*}[t]
\centering
\caption{\label{tab:posterior_fit_release}\textbf{Four-dimensional fits in public release \fitReleaseVersion{}.} $N$ counts events and $K$ gives the number of components. We list the largest number of EM iterations and the number of fits that reached the iteration limit. The final columns count fits passing all checks on the primary split and on all three splits, respectively. A dash indicates that a quantity was unavailable or the additional splits were not tested. Collections can overlap.}
\begin{tabular}{lrrrrrr}\hline
Collection & $N$ & $K$ & Max.\ EM iter. & At limit & Primary & All three \\ \hline
Joint references & 38 & 4/8 & 100 & 26 & 28 & 25 \\
GWTC and individual PE releases & 48 & 8 & 100 & 35 & 39 & -- \\
Sixteen-component refits & 2 & 16 & 144 & 0 & 2 & 2 \\
GWTC-4.1 refits & 7 & 16 & 223 & 0 & 7 & 7 \\
Extended EM & 203 & 8 & 256 & 0 & 133 & 129 \\
Spin prior CDF & 5 & -- & -- & -- & 2 & -- \\
\hline
\end{tabular}
\end{table*}

We test the distance tails for GW230820\_212515 (GWTC-4.1, IMRPhenomXPHM-SpinTaylor~\cite{LIGO-O4a-cbc-catalog_results,GWTC41PE,Colleoni2025SpinTaylor}) and GW190929\_012149 (GWTC-2.1, IMRPhenomXPHM~\cite{LIGO-O3-O3a_final-catalog,GWTC21PEv2,gwastro-mergers-IMRPhenomXP}).
We use GWOSC strain, the public PSDs and the waveform settings of each reference analysis, omitting calibration marginalization.
For each of the seven weightings, we select evaluation points from the PE samples with probabilities proportional to their weights.
At each point, ILE evaluates the likelihood on a distance grid for eight draws of the hidden spins from their native prior, \fitTailFirstPoints{} evaluations per event.
We average these profiles and remove the mean fit--ILE offset between the native $5$th- and $95$th-percentile distances.
We then compare the probability beyond the native $95$th-percentile distance.
Across the seven weightings, the ratio of fitted to directly evaluated tail probability ranges from \fitTailFirstRatioMin{} to \fitTailFirstRatioMax{} for GW230820 and from \fitTailSecondRatioMin{} to \fitTailSecondRatioMax{} for GW190929.
For GW190929 the probability-weighted rms residual in log likelihood is \fitTailSecondTailRmsMin{}--\fitTailSecondTailRmsMax{} nats, against at most \fitTailSecondBulkRmsMax{} nats in the bulk.
Changing the waveform settings shifts individual profiles by a comparable amount.
The change $\Delta\ln I$ in the integrated likelihood is estimated as the logarithm of the mean of $(1-P_{\rm ILE})/(1-P_{\rm fit})$ over the evaluation points, where $P$ is the tail probability.
Assuming agreement in the bulk, the maximum $|\Delta\ln I|$ is \fitTailFirstLnIMax{} nats for GW230820 and \fitTailSecondLnIMax{} nats for GW190929.

For GW190929 we estimate the PE tail probability at each evaluation point from the other PE samples.
We weight them with a Gaussian kernel in $(\ln\mathcal{M}_{\rm det},\eta,\chi_{\rm eff})$, of width 0.1 times the posterior standard deviation on each axis, and reweight them from the native distance prior to each weighting.
For each weighting the median effective number of PE samples beyond the 95th-percentile distance is at least \fitPeTailKernelTailNeff{}.
We bootstrap the evaluation points and PE samples. The 95th percentile of the PE/ILE tail probability ratio is at most \fitPeTailBootMax{} for each weighting.
At this kernel width the largest absolute difference in log event integral is \fitPeTailLnIFit{} nats between the fit and PE and \fitPeTailLnIPe{} nats between PE and ILE.
Over all three kernel widths (0.05, 0.1 and 0.2), the PE/ILE ratio spans \fitPeTailRatioAllMin{}--\fitPeTailRatioAllMax{} and the fit/PE ratio \fitPeTailFitRatioAllMin{}--\fitPeTailFitRatioAllMax{}.
Reweighted to the native posterior (\fitPeTailNativeEss{} effective samples), the ILE profiles put \fitPeTailNativeIle{} of the probability beyond the 95th-percentile distance of the PE samples, and the fit puts \fitPeTailNativeFit{} there.
We repeat the estimate with the public IMRPhenomTPHM and SEOBNRv5PHM analyses of GW190929~\cite{Manning2026JS,Manning2026TPHMData,Manning2026SEOBData,2022PhRvD.105h4040E,2023arXiv230318046R}, dividing out their source-frame cosmological distance prior and keeping the same 95th-percentile distance.
Over the three kernel widths their PE/ILE ratios span \fitPeSetTPHMRatioAllMin{}--\fitPeSetTPHMRatioAllMax{} and \fitPeSetSEOBRatioAllMin{}--\fitPeSetSEOBRatioAllMax{}.
Reweighted to the distance-squared prior, \fitPeSetTPHMMarginal{} and \fitPeSetSEOBMarginal{} of their samples lie beyond that distance.
The tail ratios differ between waveforms by more than their bootstrap intervals, so the waveform and analysis settings matter here.
For the GWTC-2.1 waveform settings, the PE samples assign less probability to the distance tail than the direct RIFT evaluations.

\subsection{Full-spin chart, component selection and density correction}
\label{ap:posterior_fit_full_chart}

The main paper subsection on fully precessing spins and redshift defines the chart $F_e$ and its Jacobian.
The signed residuals $U_\parallel,U_\perp$ retain the remaining transverse information; they are not independent replacement draws.
The chart is invertible on its open domain; exact equal-mass, zero-spin and transverse-cancellation boundaries require separate limiting treatment.
After the weighted standardization, EM adds a ridge of $10^{-5}$ to each standardized component covariance.

Weighted Gaussian EM operates on the principal-angle branch.
The evaluator subsequently sums periodic images of the azimuth, with images extending eight conditional angular standard deviations plus one period.
Thus we do not claim that ordinary EM directly optimizes a wrapped-mixture objective.
We compute the effective sample size $n_{\rm ESS}$ from the total weight of each group of training samples before applying the sample limit to whole groups.
Candidate component counts are
\begin{equation}
 \mathcal K(n_{\rm ESS})=\left\{
 \min\!\left(K_j,\max\!\left[1,\left\lfloor n_{\rm ESS}/c_j\right\rfloor\right]\right)
 \right\}_{j=1}^{3},
 \label{eq:posterior_fit_K_candidates}
\end{equation}
with $(K_j)=(16,32,64)$ and $(c_j)=(30,15,10)$, after duplicate counts are removed.
The final count maximizes weighted native-posterior log density on disjoint tuning groups.
The final held-out groups do not select the component count.

Writing $r=F_e(x)$, the correction predictors are
\begin{equation}
 \xi(x)=(r_{1:5},\sin r_6,\cos r_6,r_{7:9},a_1,a_2,
 \chi_{\rm eff},\chi_p),
 \label{eq:posterior_fit_correction_features}
\end{equation}
where $\chi_{\rm eff}=(s_{1z}+qs_{2z})/(1+q)$ and
\begin{equation}
 \chi_p=\max\!\left(|\boldsymbol s_{1\perp}|,
 \frac{q(4q+3)}{4+3q}|\boldsymbol s_{2\perp}|\right).
\end{equation}
These predictors are deterministic functions of the nine physical parameters.
The log-density correction $R$ defined in the main paper is trained with weighted binary log loss,
\begin{equation}
 \begin{split}
 \mathcal J(R)={}&-\tfrac12\sum_i v_i\ln\sigma(R(x_i))\\
 &{}-\frac{1}{2M}\sum_{m=1}^{M}\ln[1-\sigma(R(\widetilde x_m))],
 \end{split}
 \label{eq:posterior_fit_classifier}
\end{equation}
where $\sigma$ is the logistic function and $\widetilde x_m$ are independent physical-domain draws from the base mixture.
Both classes have total weight one half.
The finite depth-two tree leaves give finite bounds on $R$; no posterior-weight clipping is applied.
The shrinkage is $\nu=0.04$, and tuning groups select $N_{\rm tr}$ from $\{0,100,200,400\}$ using the normalized posterior score.
For independent unconditioned mixture draws $\widetilde r_m$, with $\widetilde x_m=F_e^{-1}(\widetilde r_m)$, the correction normalizer is estimated by
\begin{equation}
 Z_e\simeq\frac{1}{M}\sum_m I_{S_e}(\widetilde x_m)e^{R(\widetilde x_m)}.
 \label{eq:posterior_fit_correction_normalizer}
\end{equation}
Draws outside the allowed region contribute zero but still count toward $M$.
We checked this integral for the archived example with independent sets of Monte Carlo samples.

\subsection{Eccentric aligned-spin reconstructions}
\label{ap:posterior_fit_eccentric}

The eccentric construction retains $x=(\mathcal M_{c,\mathrm{src}},\eta,\chi_{\rm eff},e,z)$ from joint aligned-spin eccentric PE samples.
Its source analysis has its own eccentricity definition, reference frequency, distance prior and coordinate cosmology.
A transformed full-covariance posterior mixture is fitted to the joint samples and divided by the corresponding marginal PE prior.
Mean anomaly, spin difference, transverse-spin assumptions and the other omitted variables remain those of the original conditional prior.
They cannot be changed by appending independently generated values.

For the selected sources we retain the bounds of the uniform eccentricity prior.
Changing the eccentricity or effective-spin prior reweights the joint samples before projection or comparison.
An absent angle or a spin component constrained to zero in the source waveform cannot be inferred from that fit.

\section{Reference parameter-estimation priors}
\label{ap:pe_priors}

The reconstructions divide by the marginal prior on $x$ from the original PE analysis.
These priors are customary; Refs.~\cite{gwastro-PENR-RIFT,gwastro-PopulationReconstruct-Parametric-Wysocki2018,gwastro-mergers-zeeshan-gwkokab,zeeshan2026assessingwaveformsystematicsparameter} discuss them and their use in population inference, and Ref.~\cite{gwastro-PENR-RIFT} reviews priors more generally.
The full-spin reference prior is uniform in detector-frame component masses and spin magnitudes, with isotropic spin directions.
Writing $a_j=|\boldsymbol s_j|$ and $D_L=D_L(z)$ in the coordinate cosmology, its density in the full-spin coordinates of the main paper is
\begin{equation}
 \begin{split}
 p_{0,e}(x)\propto{}& I_{S_e}(x)(1+z)^2
 J(\mathcal M_{c,\mathrm{src}},\eta)\\
 &{}\times p_{0,e,D_L}(D_L(z))\left|\frac{dD_L}{dz}\right|
 \prod_{j=1}^{2}\frac{1}{4\pi a_{j,\max}a_j^2},
 \end{split}
 \label{eq:posterior_fit_native_full}
\end{equation}
where $J=\mathcal M_{c,\mathrm{src}}\eta^{-6/5}/\sqrt{1-4\eta}$ and $S_e$ includes the actual mass, spin and distance bounds.
The factor $(1+z)^2$ converts detector-frame to source-frame masses.
The distance density $p_{0,e,D_L}$ is taken from each event's analysis, including its native cosmology.
It need not be the same for different events, or use the cosmology chosen to express the fit coordinates.
A different native prior requires its own density in Eq.~\eqref{eq:posterior_fit_native_full}.

The GW150914 example uses a distance prior uniform in source-frame comoving volume and time over $100\leq D_L/\mathrm{Mpc}\leq10000$, with native Planck15 cosmology:
\begin{equation}
 p_{0,e,D_L}(D)\propto
 \left.\frac{dV_{c,n}/dz_n}{(1+z_n)D'_{L,n}(z_n)}\right|_{D_{L,n}(z_n)=D}.
 \label{eq:posterior_fit_example_distance}
\end{equation}
The subscript $n$ identifies the native cosmology.
The fit instead expresses redshift in the common coordinate cosmology defined in Sec.~\ref{ap:posterior_fit_three}.
The prior is evaluated at the same luminosity distance, without identifying the two redshifts.

\section{Likelihood fits in the population comparison}
\label{ap:archived_population_fits}

We compare two likelihood approximations for each of the \PublicCatalogEvents{} events in the catalog.
The earlier method models physical $\chi_{\rm eff}$
in a bounded quadratic mixture over $(\delta,\chi_{\rm eff})$, where
$\delta=\sqrt{1-4\eta}$. Each component describes detector-frame chirp
mass and log redshift by a conditional Gaussian. We divide out the PE prior on the parameters of the fit and fit the likelihood weighted by a common redshift density.
When evaluating the likelihood we remove this weight and the coordinate Jacobian.

The second approximation uses the effective-spin prior at fixed mass ratio as a factor in each component (Sec.~\ref{sup:release_fit_four}).
For the two examples in the main paper, GW231001\_140220 and GW230704\_212616, we use the public GWTC-4.1 \texttt{C00:IMRPhenomXPHM-SpinTaylor} samples~\cite{GWTC41PE}.
Each of these four fits fails at least one of the validation checks.

We use GWKokab~\cite{gwastro-mergers-zeeshan-gwkokab} to infer the population from public PE samples, then repeat the inference with each set of fits.
We use public PE samples from GWTC-2, GWTC-2.1 and GWTC-3~\cite{GWTC2PEv7,GWTC21PEv2,GWTC3PEv1,GWTC3PEupdated} for O1--O3, with SEOBNRv5PHM samples from Manning and O'Shaughnessy~\cite{Manning2026JS,Manning2026SEOBData} for a subset of O3 events.
For O4a we use GWTC-4.1~\cite{GWTC41PE}.
All three calculations use the same events and the same public GWTC-4.0 sensitivity estimates~\cite{GWTCFourSensitivity,essick2025compactbinarycoalescencesensitivity}.
Of the \PublicCatalogEvents{} fits in each set, \PublicEarlierPass{} pass the primary checks for the earlier method and \PublicCatalogPass{} for the method incorporating the spin prior. We include every event irrespective of the outcome of these checks.

We model the primary mass distribution by a power law plus a Gaussian peak, with $p(q\mid m_1)\propto q^\beta$ over the allowed mass range. We use an independent truncated Gaussian for $\chi_{\rm eff}$ and a merger rate per unit comoving volume and source time proportional to $(1+z)^\kappa$.

\section*{Use of large language models}
\label{app:llm}
The disclosure in the main paper also applies to this supplement. The authors take responsibility for its content.

\input{paper2_release_supplement.bbl}